\documentclass[11pt,a4paper]{article}
\usepackage[utf8]{inputenc}
\usepackage[T1]{fontenc}
\usepackage{mathptmx}
\usepackage{amsmath,amssymb}
\usepackage[margin=2cm]{geometry}
\usepackage{graphicx,booktabs,array,xcolor}
\usepackage[font=small,labelfont=bf]{caption}
\usepackage[numbers,sort&compress]{natbib}
\usepackage{authblk}
\usepackage{newunicodechar}
\usepackage[colorlinks=true,allcolors=blue]{hyperref}

\newunicodechar{ω}{\ensuremath{\omega}}
\newunicodechar{μ}{\ensuremath{\mu}}
\newunicodechar{π}{\ensuremath{\pi}}
\newunicodechar{λ}{\ensuremath{\lambda}}
\newunicodechar{φ}{\ensuremath{\phi}}
\newunicodechar{ϕ}{\ensuremath{\phi}}
\newunicodechar{ψ}{\ensuremath{\psi}}
\newunicodechar{α}{\ensuremath{\alpha}}
\newunicodechar{ε}{\ensuremath{\varepsilon}}
\newunicodechar{σ}{\ensuremath{\sigma}}
\newunicodechar{ν}{\ensuremath{\nu}}
\newunicodechar{η}{\ensuremath{\eta}}
\newunicodechar{θ}{\ensuremath{\theta}}
\newunicodechar{Δ}{\ensuremath{\Delta}}
\newunicodechar{Ω}{\ensuremath{\Omega}}
\newunicodechar{∥}{\ensuremath{\parallel}}
\newunicodechar{⊥}{\ensuremath{\perp}}
\newunicodechar{≪}{\ensuremath{\ll}}
\newunicodechar{≫}{\ensuremath{\gg}}
\newunicodechar{≈}{\ensuremath{\approx}}
\newunicodechar{×}{\ensuremath{\times}}
\newunicodechar{−}{\ensuremath{-}}
\newunicodechar{±}{\ensuremath{\pm}}
\newunicodechar{→}{\ensuremath{\rightarrow}}
\newunicodechar{√}{\ensuremath{\surd}}
\newunicodechar{∇}{\ensuremath{\nabla}}
\newunicodechar{∂}{\ensuremath{\partial}}
\newunicodechar{∝}{\ensuremath{\propto}}
\newunicodechar{≥}{\ensuremath{\geq}}
\newunicodechar{≤}{\ensuremath{\leq}}
\newunicodechar{·}{\ensuremath{\cdot}}
\newunicodechar{∼}{\ensuremath{\sim}}
\newunicodechar{½}{\ensuremath{\tfrac{1}{2}}}
\newunicodechar{°}{\textdegree{}}
\newunicodechar{Ø}{\O{}}
\newunicodechar{–}{--}
\newunicodechar{—}{---}
\newunicodechar{’}{'}
\newunicodechar{‘}{`}
\newunicodechar{“}{``}
\newunicodechar{”}{''}
\newunicodechar{Ř}{\v{R}}
\newunicodechar{ř}{\v{r}}
\newunicodechar{é}{\'e}
\newunicodechar{ö}{\"o}
\newunicodechar{è}{\`e}
\newunicodechar{ó}{\'o}
\newunicodechar{í}{\'{\i}}
\newunicodechar{ü}{\"u}
\newunicodechar{á}{\'a}
\newunicodechar{Ⅲ}{III}
\newunicodechar{ }{\,}
\newunicodechar{ }{\,}
\newunicodechar{ }{~}

\title{\textbf{Design and optimization of a Faraday shield for an in-vessel helicon antenna in the APPEL linear device}}
\author[1,2,*]{Sachin Kumar}
\author[1,2]{Shantanu Karkari}
\author[1]{Yashashri Patil}
\affil[1]{Institute for Plasma Research, Bhat, Gandhinagar 382428, Gujarat, India}
\affil[2]{Homi Bhabha National Institute, Anushaktinagar, Mumbai 400094, India}
\affil[*]{Corresponding author: sachin.kumar@ipr.res.in}
\date{}
\begin{document}
\maketitle
\vspace{-5mm}
\begin{abstract}
The integration of helicon antennas inside vacuum vessels enables close antenna--plasma coupling and compact source configurations, but high RF electric fields can induce parasitic discharges between the antenna and grounded vessel walls. This paper reports the design and characterization of a Faraday-shielded in-vessel half-helix ($m=1$) antenna, developed as the first helicon source of the Applied Plasma Physics Experiments Linear (APPEL) device. The shield consists of grounded curved copper strips at $r=65$--95~mm and was designed from first principles and three-dimensional CST simulations of the full assembly at 13.56~MHz. The shield reduces the electric field outside it by 24~dB, below the indicative argon breakdown field everywhere at 2.5~kW, while transmitting 79\% of the magnetic field per ampere. A comparison of seven configurations shows that the shield loss arises from opposite currents on the two side faces of each strip and is controlled mainly by the antenna--strip gap. This loss amounts to 12\% of the input power before ignition and falls below 0.2\% once the plasma loads the antenna. With a magnetized plasma at 0.1--0.34~T, the plasma resistance rises from about 1 to 5--7~$\Omega$ and more than half of the power is carried axially along the column. At 0.2~T the shield changes the plasma resistance by only 1.3\% while lowering the outside field by 27~dB. In initial argon operation the discharge remained inside the quartz tube, an E--H transition was observed at about 200~W and 2~Pa, and an axial field of 0.175~T raised the density five-fold to $4.9\times10^{18}$~m$^{-3}$. The results show that a strip shield with a sufficient gap screens the antenna potential at small cost in plasma coupling.
\end{abstract}


\section{Introduction}
\label{sec:intro}

Helicon sources offer high plasma densities of $10^{18}$–$10^{19}$~m$^{-3}$ at low operating pressures~\cite{boswell84,cb97,chen15,shin18,magpie12,goulding17,rapp20,thakur21}, and have also been developed at IPR~\cite{barada12,sharma18}. Such sources are essential for linear devices investigating plasma--material interactions and edge plasma physics relevant to fusion. In conventional configurations, the antenna is typically located outside a dielectric vacuum window. However, in long linear devices with non-uniform or magnetic mirror fields, plasma generated at one end may not adequately populate the magnetic flux tubes of interest. Furthermore, the dielectric window imposes limitations on RF power handling, pumping, and operational reliability~\cite{goulding17,thakur21}.

To address these limitations, an in-vessel helicon antenna has been developed as the first helicon source for the Applied Plasma Physics Experiments Linear (APPEL) device at IPR~\cite{patil23}. By positioning the antenna inside the metallic vacuum vessel, closer to the plasma, this configuration enables direct electromagnetic coupling while avoiding the constraints associated with an external antenna arrangement. The wave-coupling characteristics of the antenna are investigated in a companion paper~\cite{kumar26}. The present work focuses on a critical engineering challenge of the in-vessel configuration: controlling the RF electric fields to suppress parasitic discharges between the antenna and the grounded vacuum vessel. An in-vessel antenna operates at RF potentials of several kilovolts, with the grounded vacuum vessel separated from it by low-pressure gas. The resulting electrostatic fields can initiate parasitic capacitive discharges beyond the intended plasma volume, particularly around the antenna surface, its ends, and the feed assembly. Such discharges lead to RF power losses, sputtering of the antenna and vessel surfaces, and hinder transitions from the capacitive (E) to inductive (H) and wave (W) modes~\cite{ellingboe96,kortshagen96,suzuki98}. A grounded electrostatic (Faraday) shield is commonly employed to suppress these discharges~\cite{lieberman05,chabert11}. However, its design involves a trade-off: it must sufficiently screen the electrostatic field while allowing inductive-field penetration, whereas induced currents in the shield introduce additional RF power losses.

The Faraday shield has been studied in three communities. In ion-cyclotron heating of tokamaks, screens of conducting bars remove the parallel electric field at the plasma edge, and RF sheaths on the screen were identified as a source of impurities, which made the bar geometry, material and orientation design parameters~\cite{perkins89,myra90,noterdaeme93,bobkov10}. In inductively coupled processing plasmas, slotted shields between the coil and the window suppress capacitive coupling and window erosion while the inductive field passes through the slots~\cite{hopwood92,johnson95,piejak92}. In the RF drivers of negative-ion sources for fusion neutral beams, the Faraday screen protects the driver but carries a large share of the losses, up to 75\% of the loss power in one case, and three-dimensional calculations of this dissipation have only recently been reported~\cite{fantz09,jain18,zielke21,zielke22,lopezbruna24}. In helicon-type hydrogen discharges an internal screen was even found to hinder the transition to the wave regime at low field~\cite{rauner22}. These studies show that a shield is always a compromise between screening and power loss. This compromise has not been quantified for an in-vessel helicon antenna, where the shield must also leave a closed path for the antenna's magnetic flux, block the lines of sight from the antenna to the wall, and fit into the narrow annulus between a quartz tube and the vessel.

The design of such a shield faces four coupled challenges. The shield must (i) reduce the electric field outside it below the breakdown level of the working gas, (ii) transmit the inductive field to the plasma without forming a closed azimuthal current path, (iii) block the direct lines of sight between the high-voltage antenna and the vessel, and (iv) keep its own RF loss small. Improving one of these usually degrades another. Simplified models that treat the shield as a thin sheet carrying only a net current cannot capture where the loss arises, and a three-dimensional treatment of the complete assembly, including the shield, end flanges, feed line and vessel, is required.

The objective of this paper is to design, optimize and test a Faraday shield for the in-vessel half-helix ($m=1$) antenna of APPEL. The specific contributions are as follows. First, design criteria for the shield are derived from first principles and translated into a curved-strip geometry. Second, a parametric optimization with three-dimensional full-wave (CST) simulations compares seven shield configurations, namely curved strips, rods and a slotted cylinder, and the effects of strip density, strip width and antenna--strip gap, in vacuum and with unmagnetized and magnetized plasma. Third, the origin of the shield loss is identified as equal and opposite currents on the two side faces of each strip, which explains why the loss is controlled mainly by the antenna--strip gap. Fourth, the optimized shield is fabricated, installed in APPEL and tested in initial argon operation up to 200~W and 0.175~T, where the discharge remains confined to the quartz tube. The paper is organized as follows. Section~\ref{sec:antenna} describes the antenna and its feed. Section~\ref{sec:shield} derives the design criteria and the shield geometry. Section~\ref{sec:fields} presents the three-dimensional simulations, the comparison of shield geometries and the optimization of strip density, width and gap, the performance with plasma, and the impedance and matching. Section~\ref{sec:experiments} reports the initial plasma experiments, and Sections~\ref{sec:discussion} and~\ref{sec:conclusions} discuss the results and conclude.

\section{The in-vessel helical antenna assembly}
\label{sec:antenna}
\begin{figure}[!htbp]
\centering
\includegraphics[width=0.95\textwidth]{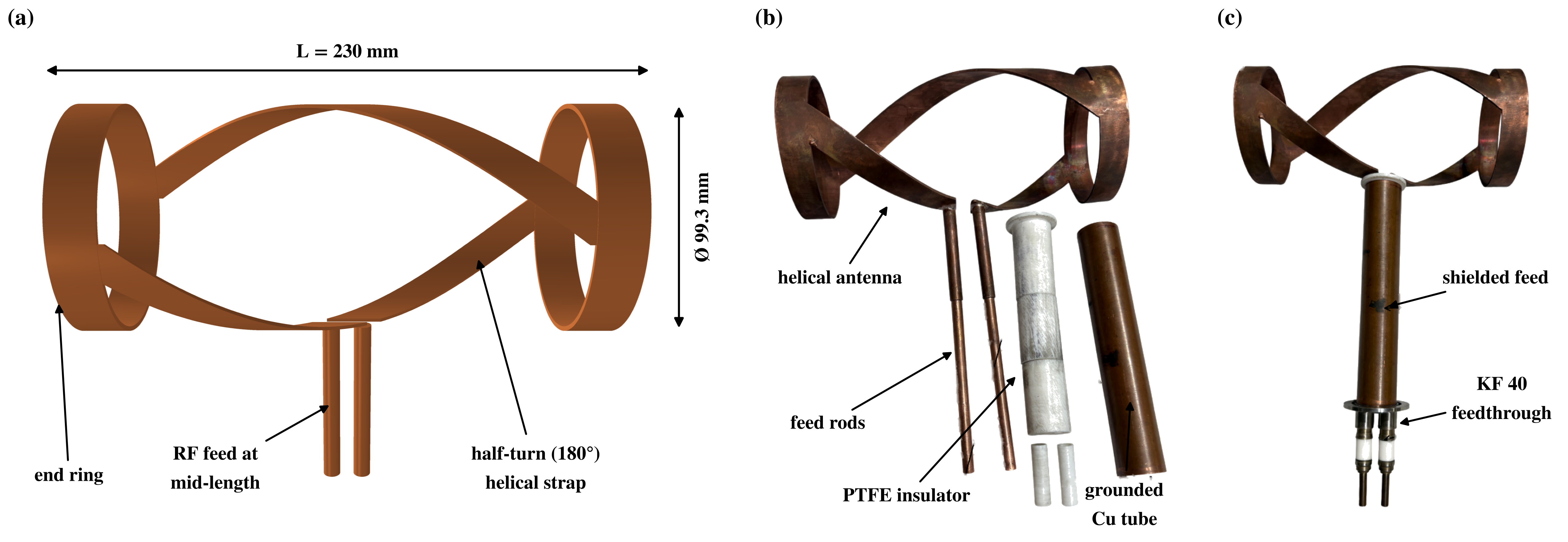}
\caption{Half-wavelength helical ($m=1$) antenna: (a) 3-D model; (b) hardware
before assembly: copper antenna, feed rods, PTFE insulator and grounded copper
tube; (c) assembled antenna with the shielded feed and KF~40 feedthrough.}
\label{fig:1}
\end{figure}

The m = 1 helicon mode, which gives the highest plasma densities, requires an azimuthally asymmetric RF drive ~\cite{chen91,light95,chen96}. The antenna (Fig.~\ref{fig:1}) consists of two end rings joined by two helical copper straps (20 mm wide), each twisted through 180° over an axial length L = 230 mm, with inner and outer diameters of 95.3 and 99.3 mm. RF power is fed across a gap at mid-length through two copper rods, which run in a PTFE insulator inside a grounded copper tube and are connected to a high-current KF~40 feedthrough (Fig.~\ref{fig:1}(b, c)). This shielded feed prevents parasitic discharges along the feed path inside
the vessel. The antenna length sets the dominant axial wavenumber
$k_\parallel \approx \pi/L$, while the twist direction of the helical straps
favours one direction of rotation of the $m=1$ mode.

In the helicon limit (ω\textsubscript{ci} ≪ ω ≪ ω\textsubscript{ce}, ω\textsubscript{pe}\textsuperscript{2} ≫ ωω\textsubscript{ce}), the dispersion relation for a uniform column of radius \emph{a} simplifies to ~\cite{chen91,chen96}

\begin{equation}
k\,k_{\parallel} = \frac{\omega \mu_0 n_e e}{B_0},
\label{eq:dispersion}
\end{equation}
where k = (k\textsubscript{∥}\textsuperscript{2} + k\textsubscript{⊥}\textsuperscript{2})\textsuperscript{1/2} and, for a column bounded by an insulating wall, k ≈ k\textsubscript{⊥} ≈ 3.83/a (first root of J\textsubscript{1}) ~\cite{chen91,klozen65}. The axial wavelength is then

\begin{equation}
\lambda = \frac{2\pi}{k_{\parallel}} \approx \frac{3.83\, B_0}{\mu_0 n_e e f a}.
\label{eq:wavelength}
\end{equation}
Equation~(\ref{eq:wavelength}) fixes the ratio n\textsubscript{e}/B\textsubscript{0} for a given wavelength. For λ ≈ 2L = 46 cm and a = 45 mm, the resonant density is 6.8 × 10\textsuperscript{18} m\textsuperscript{−3} at 0.1 T, 1.4 × 10\textsuperscript{19} m\textsuperscript{−3} at 0.2 T and 2.7 × 10\textsuperscript{19} m\textsuperscript{−3} at 0.4 T, so the antenna targets the high-density helicon regime. At lower densities the coupling relies on the broad k\textsubscript{∥} spectrum of the finite antenna and, at low fields, on the Trivelpiece–Gould branch~\cite{tg59,shamrai96,arnush00}.

\begin{figure}[!htbp]
\centering
\includegraphics[width=0.75\textwidth]{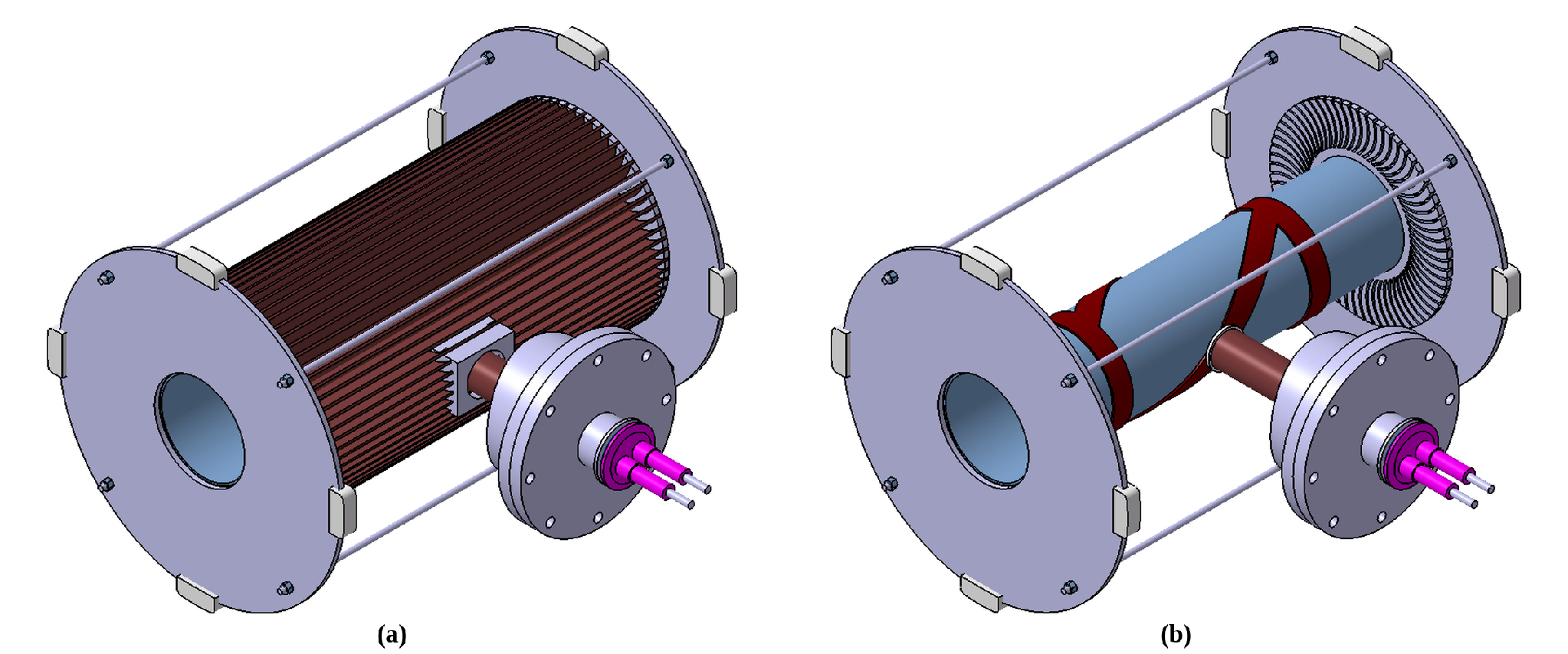}
\caption{CAD model of the source: (a) complete assembly including the strip shield; (b) with the strips removed, showing the helical antenna on the quartz tube and the curved locating slots in the end flange.}
\label{fig:2}
\end{figure}

Because the antenna lies entirely inside the APPEL vessel, it must remain electrically isolated from the grounded vessel wall, and the design must address the antenna, the radial RF feed and a Faraday shield occupying the annular space between the antenna and the wall (Fig.~\ref{fig:2}). The antenna is mounted on a quartz tube (inner and outer diameters 91 and 95 mm, length 400 mm, ε\textsubscript{r} = 3.8), which is held at both ends by two stainless-steel (SS 304) end flanges. Each flange has 65 curved, wire-cut slots on its inner face that locate the curved copper strips of the shield. The assembly hangs inside the APPEL vacuum vessel (two SS 304 sections of 316 mm inner diameter, 3.5 m long in total) ~\cite{patil23}, with the antenna centre 0.30 m from the source-end flange. 
The wave coupling of the shielded antenna is analysed in a companion paper with a semi-analytic layered full-wave model~\cite{kumar26}. The present paper uses three-dimensional CST simulations of the as-built assembly, including the feed line, and concentrates on the shield design, its losses and screening, and the initial plasma operation.

RF power reaches the antenna through a KF 40 feedthrough on a radial port. Two 10 mm copper stubs leave the feed gap radially; at r = 115 mm they join 8 mm PTFE-insulated copper rods inside a grounded copper tube of 31.2 mm inner diameter, which run 0.21 m to the feedthrough. This shielded two-wire line has a characteristic impedance of about 66 Ω ~\cite{kumar26}.

The impedance of the antenna in air, without the shield, was measured with a vector network analyser at the air side of the feedthrough and is analysed in detail in Ref.~\cite{kumar26}. At 13.56~MHz the series resistance is 0.80~$\Omega$ and the inductance 623~nH ($Q = 66$). Below 10~MHz the inductance is constant, $L_0 = 589$~nH, and the rise above 10~MHz follows from a stray capacitance of about 13~pF in parallel with the antenna~\cite{kumar26}. The measured 0.80~$\Omega$, which includes the feedthrough and the air-side connection, is used as the circuit loss $R_c$ in Section~\ref{sec:fields}. The CST inductance of the antenna with its feed (0.41~$\mu$H, Table~\ref{tab:designs}) is lower than $L_0$ because the air-side connection is not part of the model. An L-type matching network transforms this load to 50~$\Omega$, as described in Section~\ref{sec:impedance_sim}.

\section{Design of the Faraday shield}
\label{sec:shield}
\subsection{Design criteria}
\label{sec:criteria}

The shield was designed to meet four criteria: (1) terminate the electrostatic
field of the antenna on a grounded surface; (2) transmit the inductive field,
which requires that no closed azimuthal current path surrounds the antenna;
(3) block direct lines of sight between the high-voltage antenna conductors and
the vessel; and (4) keep the RF loss low, while remaining mechanically robust,
allowing gas conductance and allowing the transparency to be adjusted. The
shield was designed from these first principles, and each design choice was
then confirmed by three-dimensional simulation (Section~\ref{sec:fields}) and by confinement
of the discharge in the experiment (Section~\ref{sec:experiments}).

The antenna field is the sum of an electrostatic part, set by the RF scalar
potential $\phi$, and an inductive part, set by the vector potential
$\mathbf{A}$:
\begin{equation}
\mathbf{E} = -\nabla\phi - \frac{\partial \mathbf{A}}{\partial t}.
\label{eq:Efield}
\end{equation}
A grounded conductor is an equipotential surface ($\phi = 0$) and therefore
short-circuits the electrostatic term. The inductive term is screened only if
image currents can circulate around the magnetic flux. By Faraday's law, the
induced field on a loop of radius $a = 45$~mm inside the tube is
$E_{\mathrm{ind}} \approx \tfrac{1}{2}\,\omega\mu_0 |H|\,a$. A continuous
grounded cylinder of radius $r_s$ around an antenna of radius $r_a$ acts as a
shorted secondary winding and reduces the antenna inductance
to~\cite{grover46,piejak92}
\begin{equation}
L_{\mathrm{eff}} = L_0\left[1-\left(\frac{r_a}{r_s}\right)^{2}\right].
\label{eq:Leff}
\end{equation}
For $r_a = 49.65$~mm, a closed cylinder at $r_s = 65$~mm would remove 58\% of
the inductive flux, and one at 95~mm would still remove 27\%. Moving a closed
screen outward is therefore not sufficient: the shield must be divided into
separate axial elements, grounded only at their ends, so that no macroscopic
azimuthal current ($I_\theta \to 0$) can flow around the antenna.
Equation~(\ref{eq:Leff}) also shows that the induced currents grow rapidly as
the shield approaches the antenna, which anticipates the strong effect of the
antenna--shield gap found in Section~\ref{sec:gap}.

\subsection{Shield geometry}
\label{sec:geometry}

\begin{figure}[!htbp]
\centering
\includegraphics[width=\textwidth]{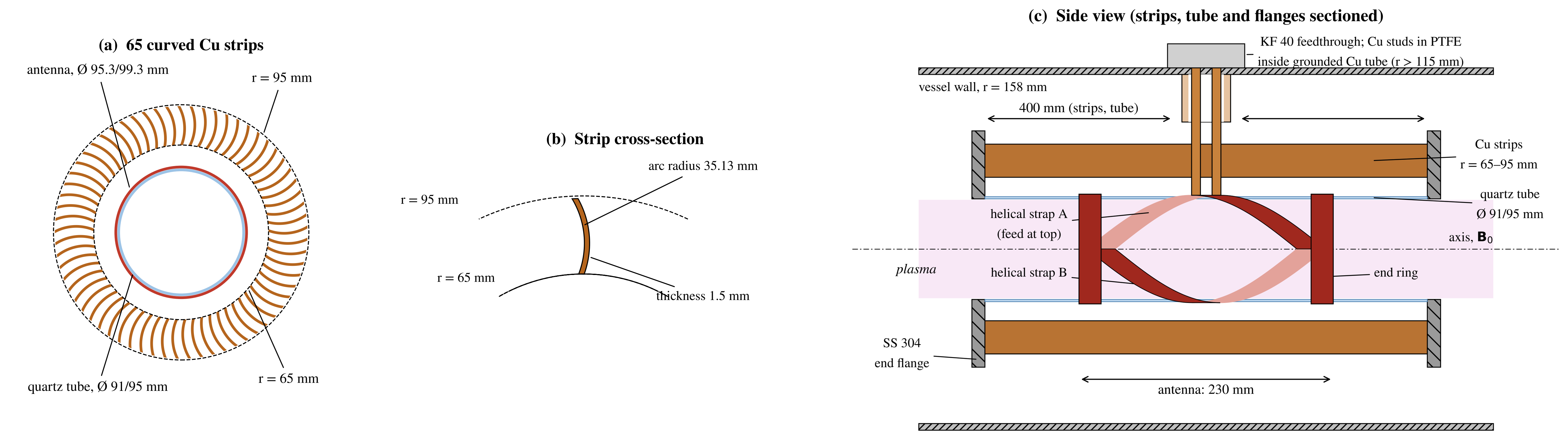}
\caption{Geometry of the strip shield: (a) cross-section with the strips in
$r = 65$--95~mm around the antenna and quartz tube; (b) cross-section of one
strip; (c) side view with the strips, quartz tube and end flanges sectioned.}
\label{fig:shieldgeom}
\end{figure}

The geometry of the shield is shown in Fig.~\ref{fig:shieldgeom}. Each strip
is a $400 \times 40 \times 2$~mm copper sheet bent to a circular arc of radius
35.13~mm. The two SS~304 end flanges provide 65 equally spaced curved slots
between $r = 65$ and 95~mm; four adjacent positions are left empty over the
whole length to pass the RF feed, so that the shield consists of 61
strips~\cite{kumar26}. The slots fix the shape, inclination and pitch of the
strips, ground both ends of each strip through a low-impedance path, and allow
any strip to be removed so that the strip density can be changed. The strips
are inclined to the radial direction, so that, seen from the antenna,
consecutive strips overlap. The 65 positions correspond to an angular pitch of
5.5\textdegree, i.e.\ a circumferential pitch of 6.3~mm at the inner radius
and 9.2~mm at the outer radius, and the gap between adjacent strips widens
from 3.6~mm at their inner edge to 6.5~mm at their outer edge. The shield
encloses the antenna (outer radius 49.65~mm) with a radial clearance of
15.35~mm.

\textbf{Line-of-sight blocking.} For flat strips of width $w$ crossing a radial depth
$\Delta r = 30$~mm, the inclination to the radial direction is
$\cos\alpha = \Delta r/w$, and each strip subtends an azimuthal sector
$\Delta\varphi$. The average number of strips crossed by a radial line is
$N_\times = N_s\,\Delta\varphi/2\pi$, and full coverage requires
$N_\times \geq 1$. For 40~mm strips ($\alpha = 41.4^\circ$,
$\Delta\varphi = 14.5^\circ$) this gives $N_\times = 2.4$ for the 61 installed
strips, and $N_\times = 2.0$ even with 49 strips. The as-built shield therefore
blocks every radial line of sight except at the four empty positions of the
feed. The CST model of Section~\ref{sec:fields} uses a more conservative geometry: the 65
curved strips of the original CAD (40~mm wide across $r = 55$--95~mm) cut at
$r = 65$~mm, which leaves 30~mm wide strips, 1.1 strips crossed per radial line
on average and 20\% of the radial lines open, with a window cut around the
feed. Its screening is therefore a lower bound for the as-built shield, while
the strip loss, which is set by the inner strip edges (Section~\ref{sec:density}), is only
weakly affected by the strip width. The gap between adjacent strips
(3.6--6.5~mm) is much smaller than the electron mean free path at 1.2~Pa (about
34~mm), so electrons cross the gaps without ionizing collisions and no
avalanche can develop in them, while the gaps keep the neutral pressure equal
inside and outside the shield.



\textbf{Electrostatic screening.} At 13.56~MHz the free-space wavelength
(22~m) is far larger than the shield, so the field near the shield is
quasi-static. An electrostatic field entering a channel of width $g$ and depth
$t$ between grounded walls then decays approximately as~\cite{jackson99}
\begin{equation}
\frac{E(t)}{E(0)} \approx \exp\left(-\frac{\pi t}{g}\right),
\end{equation}
while outside a periodic array of grounded conductors of period $p$ the
non-uniform part of the potential decays as $\exp(-2\pi x/p)$ with distance
$x$~\cite{jackson99}. For the strips, the channel depth is the strip width
(30--40~mm) and the gap is 3.6--6.5~mm, so the transmitted electrostatic field
is negligible. Rods or a thin slotted wall, by contrast, have channel depths of
only 2--4~mm and leave a much larger fraction of the radial lines open; both
are compared with the strips in Section~\ref{sec:designs}.


\textbf{Material.} At 13.56~MHz the skin depth in copper is 18~$\mu$m, and the
surface resistance $R_s = (\pi f \mu_0/\sigma)^{1/2}$ is 0.96~m$\Omega$ for
copper ($\sigma = 5.8\times10^{7}$~S\,m$^{-1}$) and 6.2~m$\Omega$ for SS~304
($\sigma = 1.39\times10^{6}$~S\,m$^{-1}$). For the same current, copper strips
therefore dissipate 6.4 times less power than stainless-steel strips. The end
flanges are made of SS~304 for mechanical strength; they carry the strip
currents only over a short path at the ends of the shield, where the antenna
field is weak. The strip thickness of 2~mm ($\approx 110$ skin depths) is set by
the stiffness required over the 400~mm length, not by the electrical
requirement.

\begin{figure}[!htbp]
\centering
\includegraphics[width=1\textwidth]{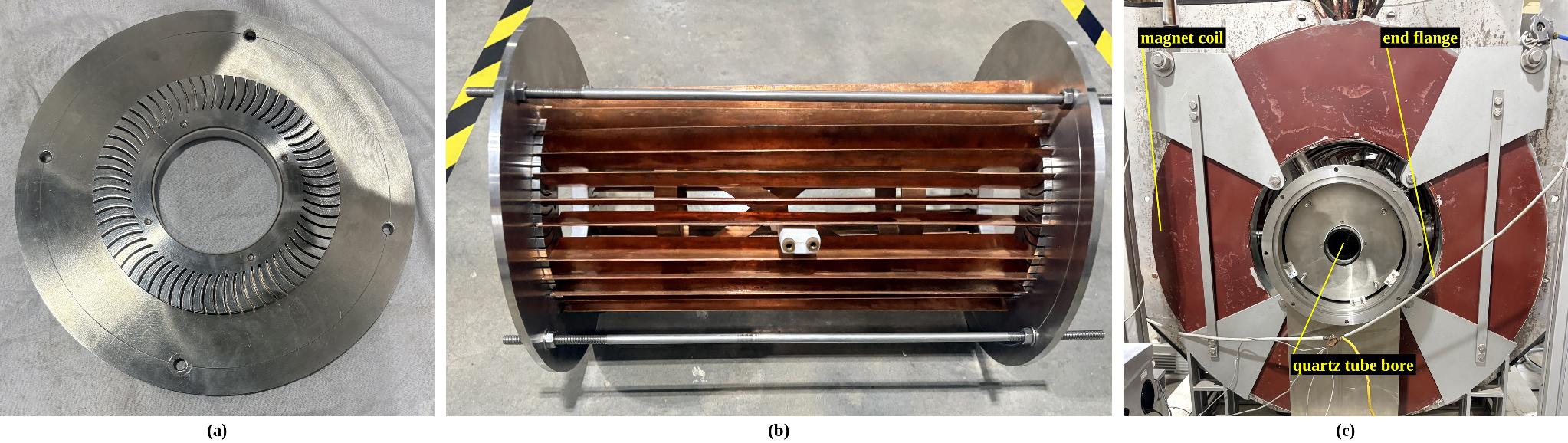}
\caption{Shield hardware: (a) end flange with 65 curved slots; (b) assembled shield; (c) source installed in APPEL, viewed from the source end.}
\label{fig:shieldphoto}
\end{figure}

\section{Three-dimensional field simulations}
\label{sec:fields}

\subsection{Model and method}
\label{sec:model}

The antenna-assembly source was simulated with the frequency-domain solver of CST Studio
Suite~2019~\cite{cst19} at 13.56~MHz on a tetrahedral mesh. The model is built
directly from the CAD assembly and contains the antenna, the copper strips, the
SS~304 end flanges, studs, ground posts and vessel section, the quartz tube
($\varepsilon_r = 3.78$), the PTFE insulation, and the complete feed line with
its grounded copper tube. All metals are lossy and are treated with a
surface-impedance model (copper, $\sigma = 5.8\times10^{7}$~S\,m$^{-1}$;
SS~304, $\sigma = 1.39\times10^{6}$~S\,m$^{-1}$), which is valid here since the
skin depth is far smaller than any conductor thickness. The vessel section is a
grounded enclosure of radius 158~mm, and the computational domain is closed by
electric boundaries 50~mm beyond the model, with a vacuum background. The
antenna is driven through a single-ended discrete port at the feedthrough,
connected to the hot feed rod with the return rod grounded, without a matching
network. This excitation, with the port at the feedthrough and the 0.21~m shielded feed line included, differs from the feed representation of the layered model of Ref.~\cite{kumar26}, so absolute values of the antenna inductance and of the screening differ between the two studies, while the trends agree. All fields and losses are scaled to an input power of 2.5~kW, so that
the absolute fields correspond to the antenna current produced by that power.
Field magnitudes are amplitudes of the time-harmonic field,
$|E| = (|E_x|^2 + |E_y|^2 + |E_z|^2)^{1/2}$, and are independent of the
reference phase. The vacuum and unmagnetized-plasma cases use adaptive mesh
refinement; the magnetized cases use second-order elements on a mesh refined
to 10~mm in the plasma, as discussed in Section~\ref{sec:magplasma}.

The plasma is represented as a cold, uniform column filling the quartz tube,
with $n_e = 10^{19}$~m$^{-3}$ without magnetic field and a density increased
with the field in the magnetized cases (Section~\ref{sec:magplasma}), and a
collision frequency $\nu = 7\times10^{7}$~s$^{-1}$ for argon. Without magnetic
field it is a Drude medium; with the APPEL field it is a gyrotropic medium with
the bias along the axis, described by the cold-plasma dielectric
tensor~\cite{stix92} and implemented as introduced for ICRF antenna
design~\cite{louche17}. Along the antenna the static field varies from
$-7$ to $+4$\% axially and by 2\% across the tube, so a uniform bias is used. The long
plasma column of APPEL is represented by absorbing plasma sections at both ends
($200 < |z| < 270$~mm, collision frequency increased to $7\times10^{8}$ and
$3.5\times10^{9}$~s$^{-1}$ in two steps) to suppress reflections. Full-wave
models of helicon antennas with realistic geometry have been reported with
other codes~\cite{melazzi14,granetzny25}; the present model adds the shield,
flanges, feed and vessel.

\begin{figure}[!h]
\centering
\includegraphics[width=0.4\textwidth]{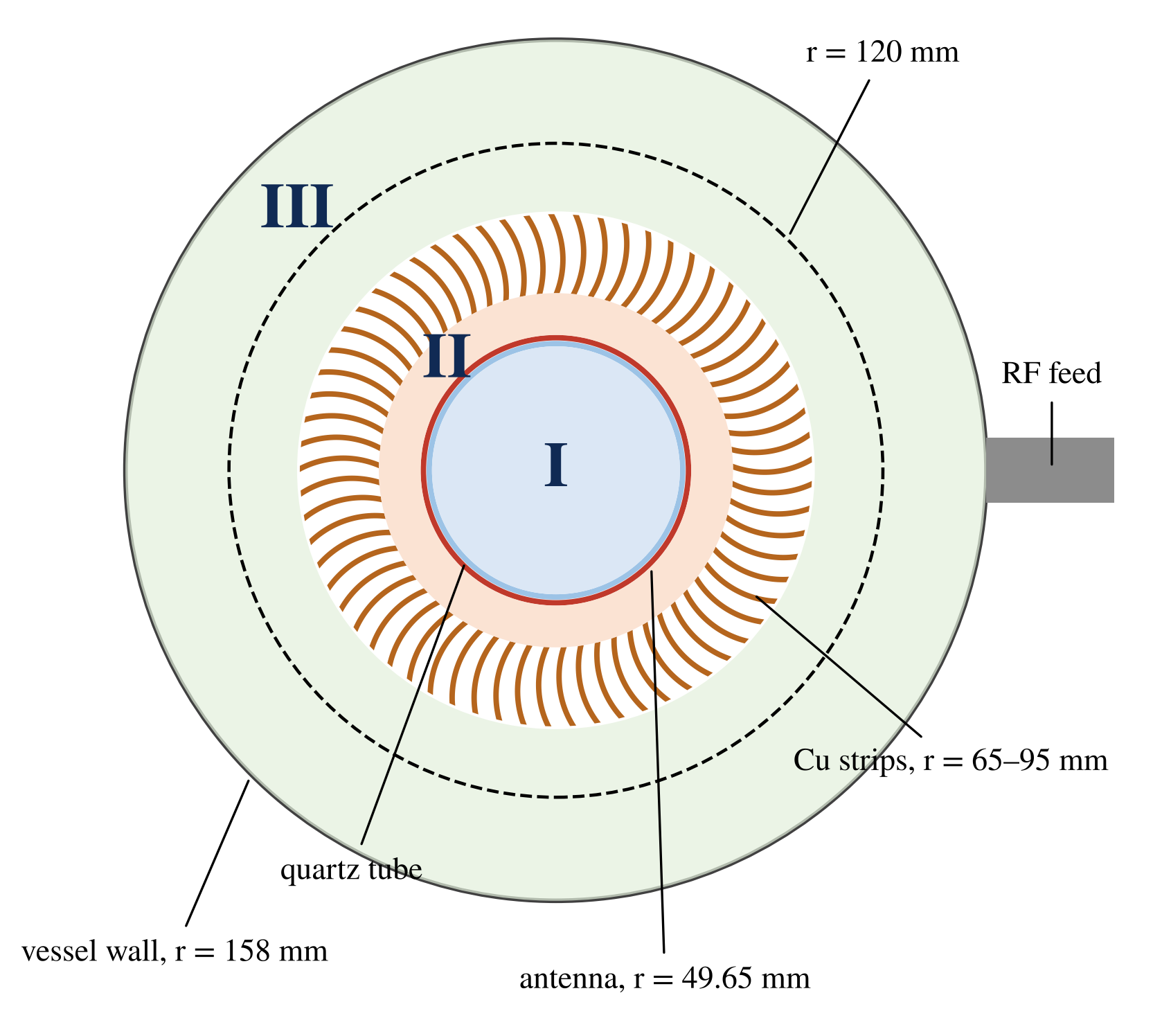}
\caption{Cross-section of the model at the antenna centre ($z = 0$) with the
strips at $r = 65$--95~mm and the field-sampling regions: I, inside the quartz
tube; II, between antenna and shield; III, between shield and vessel wall;
dashed circle: $r = 120$~mm.}
\label{fig:regions}
\end{figure}

The origin $(r, z) = (0, 0)$ is at the antenna centre, and the device axis is
the $z$ axis. Three regions are distinguished (Fig.~\ref{fig:regions}):
Region~I, inside the quartz tube ($r < 45.5$~mm), where the plasma should form;
Region~II, between the antenna and the shield ($49.65 < r < 65$~mm); and
Region~III, between the shield and the vessel wall ($95 < r < 158$~mm), where
parasitic discharges must be prevented, sampled at $r = 120$~mm. To judge where
a parasitic discharge could start, a field of 3~kV\,m$^{-1}$ is used as an
indicative threshold, since RF breakdown of argon at 1--2~Pa over gaps of a few
centimetres requires fields of this order~\cite{lisovskiy98,raizer91}. The
conclusions do not depend on the exact value: the shield lowers the median
field in Region~III by a factor of about 16 (24~dB), and no point in this
region exceeds the threshold.

\begin{figure}[!h]
\centering
\includegraphics[width=\textwidth]{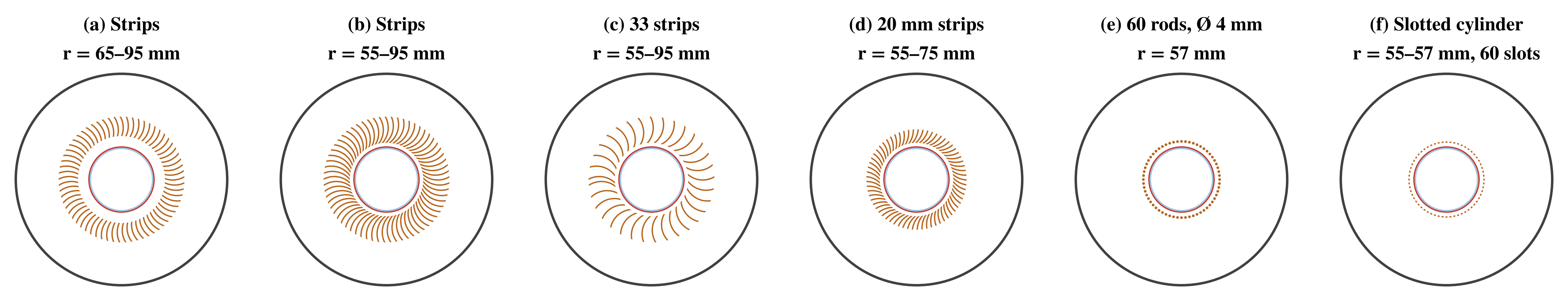}
\caption{Cross-sections ($z = -50$~mm) of the simulated shield geometries:
(a) strips, $r = 65$--95~mm; (b) strips, $r = 55$--95~mm; (c) 33 strips;
(d) half-width strips ($r = 55$--75~mm); (e) 60 rods; (f) slotted cylinder.}
\label{fig:designs}
\end{figure}

Seven configurations were simulated with the same antenna, feed, flanges and
grounding (Fig.~\ref{fig:designs}). Besides the case without a shield and the
strip shield at $r = 65$--95~mm, the same strips were extended inward to
$r = 55$--95~mm. Four further variants were placed at an inner radius of
55~mm: strips of half the width ($r = 55$--75~mm), half the number of strips
(33), 60 copper rods of 4~mm diameter on $r = 57$~mm, and a 2~mm thick copper
cylinder ($r = 55$--57~mm) with 60 axial slots of 3~mm width. Placing the rods
and the slotted cylinder at the inner radius of the $r = 55$--95~mm strips
allows the three shield geometries to be compared at the same distance from the
antenna. With plasma, the case without a shield was simulated with the same
model and settings as the shielded cases, with only the strips removed
(Tables~\ref{tab:gap} and~\ref{tab:magplasma}).

\subsection{Fields with and without the shield}

\begin{figure}[!htbp]
\centering
\includegraphics[width=0.55\textwidth]{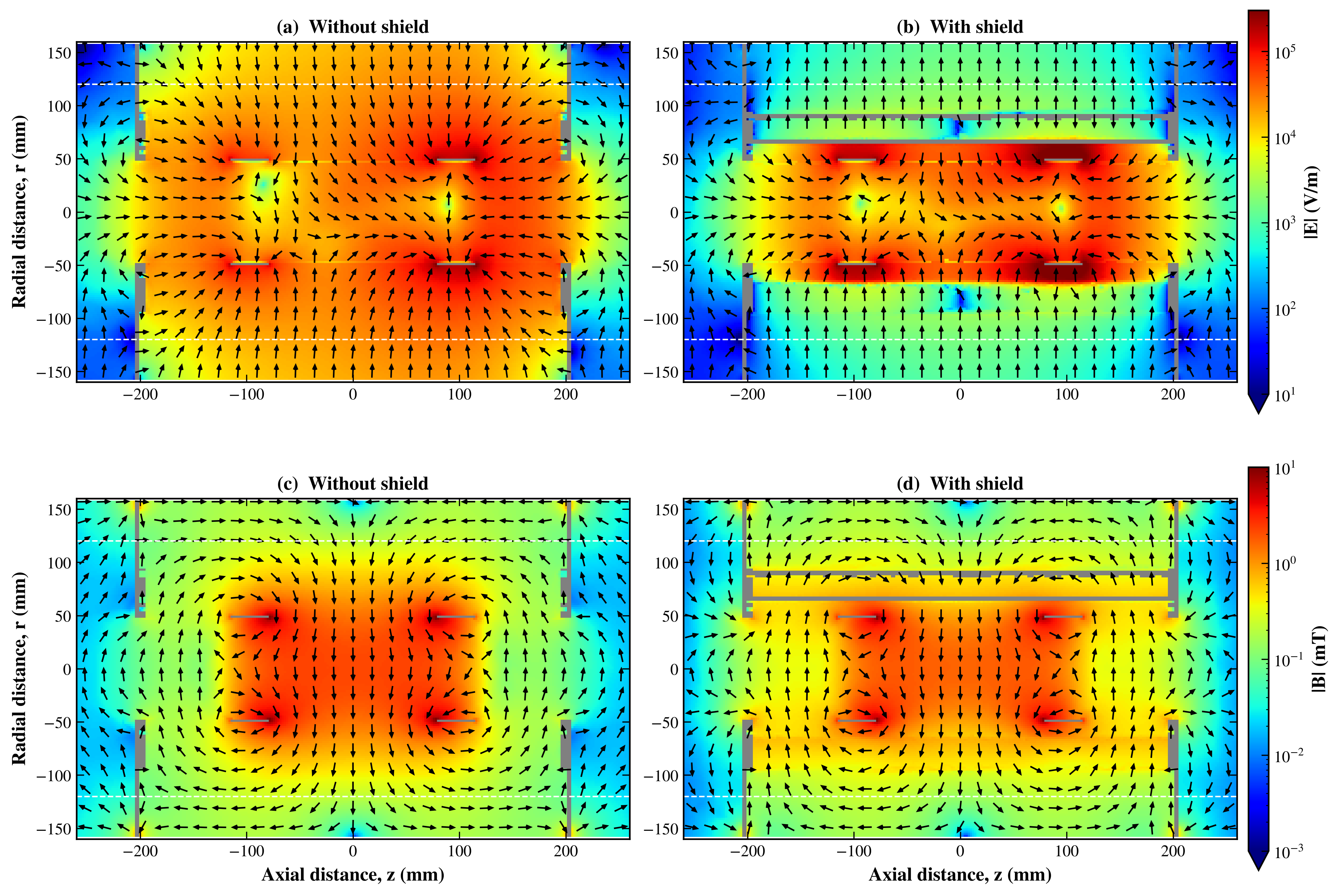}
\caption{Electric (a, b) and magnetic (c, d) field amplitude on the plane
through the axis ($y = 0$), without (a, c) and with (b, d) the strip shield
($r = 65$--95~mm), at 2.5~kW. Colour: amplitude on a logarithmic scale;
arrows: direction of the in-plane field at the phase of maximum field energy;
grey: metal.}
\label{fig:maps_rz}
\end{figure}

\begin{figure}[!htbp]
\centering
\includegraphics[width=0.45\textwidth]{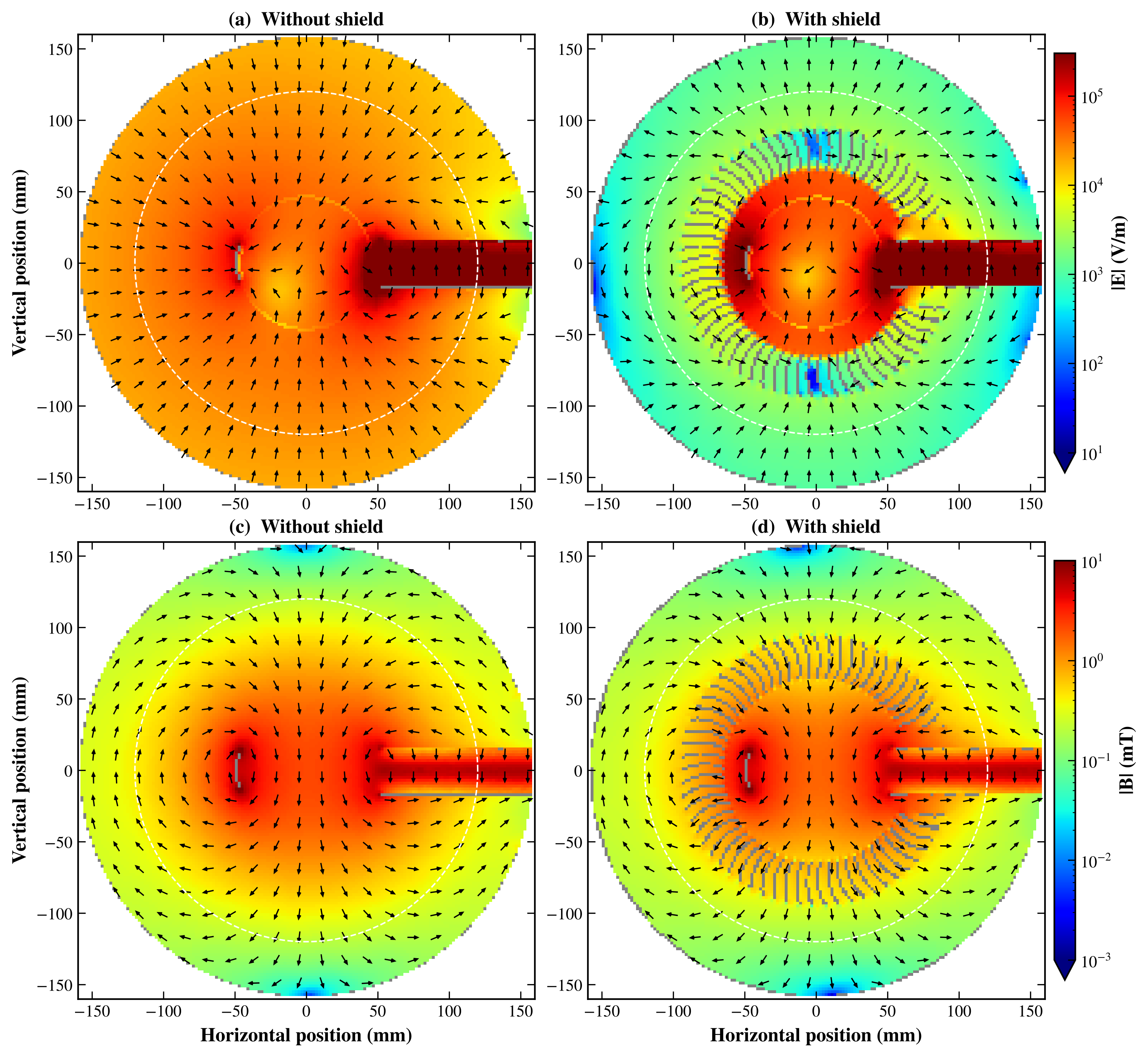}
\caption{Electric (a, b) and magnetic (c, d) field amplitude on the transverse
plane at the antenna mid-plane, without (a, c) and with (b, d) the strip
shield, at 2.5~kW; the RF feed enters from the right.}
\label{fig:maps_xsec}
\end{figure}

Figures~\ref{fig:maps_rz} and~\ref{fig:maps_xsec} show the electric and
magnetic fields on the plane through the axis and on the transverse plane at
the antenna mid-plane, without the shield and with the strip shield at
$r = 65$--95~mm. Without the shield the electric field fills the whole vessel:
the antenna conductors, at high RF potential, face the wall directly, and the
field between antenna and wall exceeds 10~kV\,m$^{-1}$ over most of
Region~III. With the shield the field is terminated on the strips: outside
them it falls to about 1~kV\,m$^{-1}$, and the residual field is nearly
uniform around the circumference. The magnetic field, in contrast, has the
same pattern with and without the shield. The arrows show that the magnetic
field lines still close around the antenna through the gaps between the
strips, while the electric field outside the shield, which without the shield
has a large axial component, becomes almost purely radial between the strips
and the wall.

\begin{figure}[!htbp]
\centering
\includegraphics[width=0.95\textwidth]{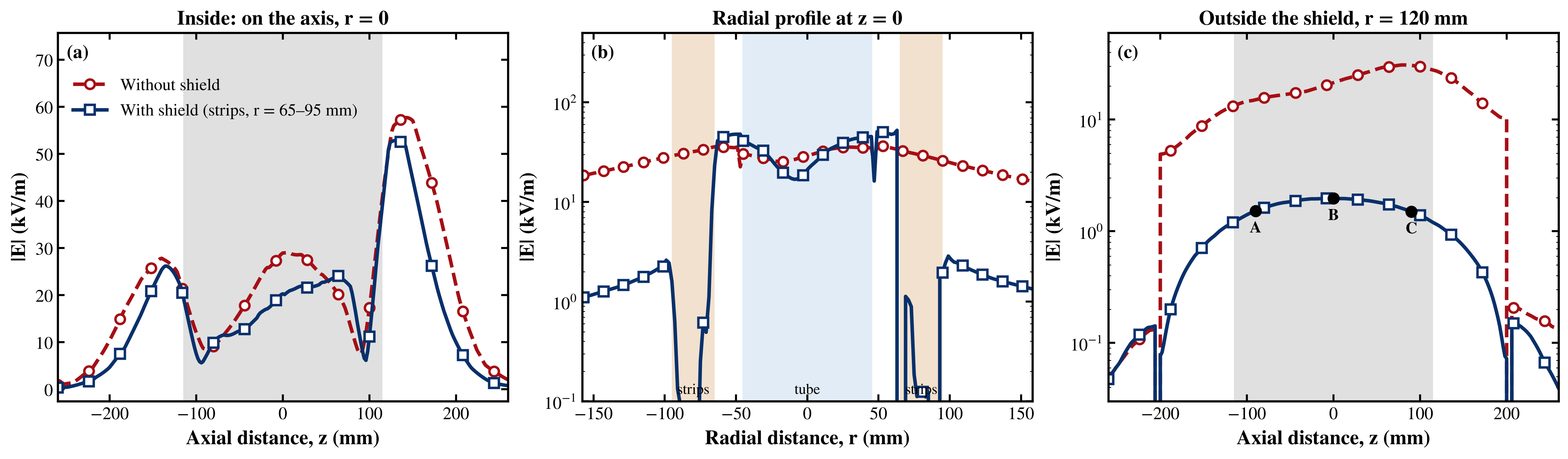}
\caption{Electric field without and with the strip shield (vacuum, 2.5~kW):
(a) on the axis; (b) radially at $z = 0$ (blue: tube; brown: strips);
(c) along $r = 120$~mm, with points A, B and C at $z = -90$, 0 and $+90$~mm.
Grey: antenna span.}
\label{fig:profilesE}
\end{figure}

\begin{figure}[!htbp]
\centering
\includegraphics[width=0.95\textwidth]{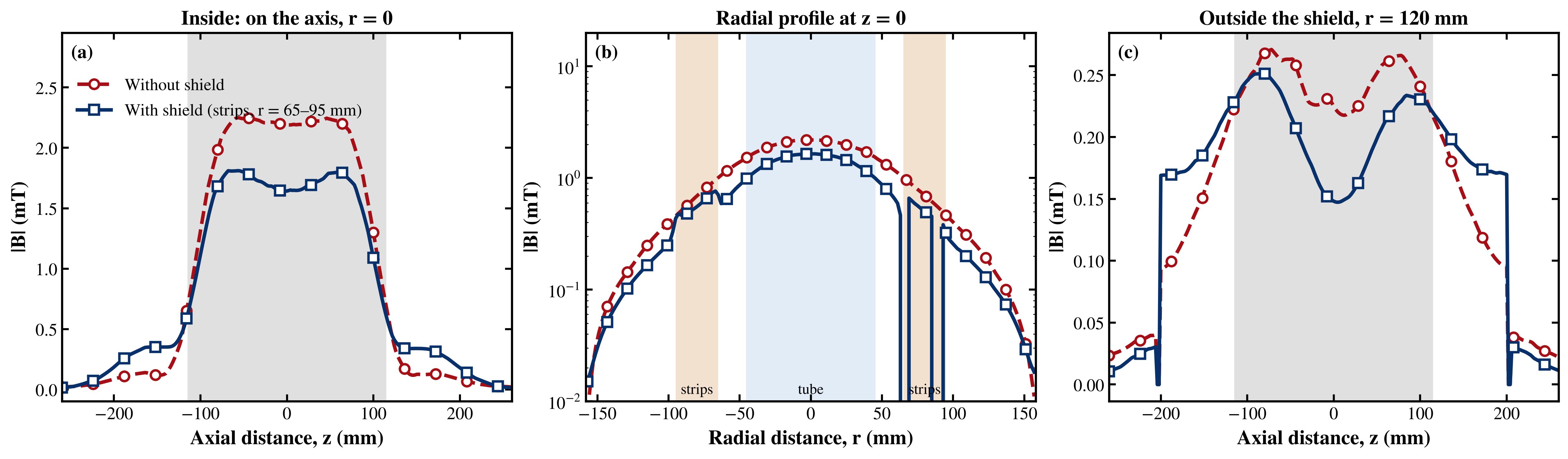}
\caption{Magnetic field amplitude without and with the strip shield
($r = 65$--95~mm) at 2.5~kW: (a) along the axis; (b) radially through the
antenna centre; (c) along $r = 120$~mm outside the shield.}
\label{fig:profilesB}
\end{figure}

\textbf{Inside and outside the shield.} Figure~\ref{fig:profilesE} gives the
electric field along the axis (Region~I), radially through the antenna centre,
and along $r = 120$~mm outside the shield (Region~III). Inside the tube the
field peaks under the antenna, and the shape of the profile is unchanged by the
shield. Its value at the centre falls from 28.9 to 20.3~kV\,m$^{-1}$ at the
same 2.5~kW: part of this reduction is due to the lower antenna current with
the shield, and the remainder follows the reduction of the inductive field per
ampere (Fig.~\ref{fig:profilesB}). Per ampere of antenna current, the field
inside the tube falls to about 75\% of its unshielded value, close to the 79\%
found for the magnetic field. The field inside the tube is therefore
predominantly inductive, as required. Outside the shield the reduction is much
stronger. Along $r = 120$~mm the unshielded field is 15.1, 21.4 and
30.6~kV\,m$^{-1}$ at points A, B and C ($z = -90$, 0 and $+90$~mm) and averages
18.4~kV\,m$^{-1}$ over the shield length; with the shield it is 1.5, 2.0 and
1.5~kV\,m$^{-1}$ and averages 1.25~kV\,m$^{-1}$. The ratio of the field inside
the tube to the field outside at the antenna mid-plane therefore rises from 1.4
without the shield to 10 with it. The radial profile shows the action of the shield. The field keeps its shape inside the tube, drops by more than an order of magnitude across the strips, and remains low up to the wall. The sharp drops in the radial profiles occur where the sampling line crosses the antenna or a strip, since the field inside a conductor vanishes. The
strips are curved, so most radial lines cross at least one strip. The small step at the antenna ($r \approx 50$~mm) is the jump of the tangential magnetic field across the antenna current sheet.

\textbf{Magnetic field.} The shield has a much smaller effect on the magnetic
field (Fig.~\ref{fig:profilesB}). On the axis at the antenna centre the field falls from 2.19 to 1.64~mT at 2.5~kW; per ampere of antenna current the shield transmits 79\% of the unshielded field, and the axial profile keeps its shape, with maxima under the end rings. The magnetic flux passes through the gaps between the strips, and since the strips are grounded only at their ends, no net azimuthal current can flow to cancel it; the small reduction is due to the currents induced on the strip faces (Section~\ref{sec:density}). Outside the shield ($r = 120$~mm) the field at the mid-plane decreases from 0.22 to 0.15~mT, whereas beyond the ends of the antenna, where the antenna field is weak and the strips carry little induced current, it is almost unchanged. Averaged over Region~III, the magnetic field is therefore reduced by only 0.2~dB (median), against 24~dB for the electric field (Table~\ref{tab:designs}). This is the intended action of a Faraday shield: the electrostatic term of Eq. (\ref{eq:Efield}) is short-circuited, while the inductive term is transmitted.

\subsection{Comparison of shield geometries}
\label{sec:designs}
Table~\ref{tab:designs} summarizes the antenna impedance, the loss in the
shield and the screening for all configurations in vacuum. Every shield reduces
the median electric field in Region~III by 24--27~dB, to about
1~kV\,m$^{-1}$, and leaves no point of Region~III above the
3~kV\,m$^{-1}$ threshold, whereas without a shield 99\% of Region~III exceeds
it. The geometries differ much more in what they cost: they lower the antenna
inductance by 5--16\%, reduce the magnetic field per ampere on the axis to
66--79\% of the unshielded value, and dissipate 312--831~W of the 2.5~kW.

\begin{table}[!htbp]
\centering
\caption{Simulated shield performance in vacuum (13.56~MHz, 2.5~kW). $R$, $L$:
antenna resistance and inductance at the feedthrough; $P_{\mathrm{sh}}$: loss
in the shield; $B/I$: axial magnetic field per ampere relative to no shield;
$E_{\mathrm{out}}$: median electric field in Region~III; $S_E$, $S_B$:
electric and magnetic screening (median field in Region~III without/with the
shield).}
\label{tab:designs}
\small
\setlength{\tabcolsep}{4pt}
\begin{tabular}{lccccccc}
\toprule
Configuration & $R$ & $L$ & $P_{\mathrm{sh}}$ & $B/I$ & $E_{\mathrm{out}}$ & $S_E$ & $S_B$ \\
 & (m$\Omega$) & ($\mu$H) & (W) & (\%) & (kV/m) & (dB) & (dB) \\
\midrule
No shield                         & 77  & 0.413 & 0   & 100 & 19.0 & --   & --  \\
Strips, 65--95~mm                 & 86  & 0.387 & 312 & 79  & 1.19 & 24.0 & 0.2 \\
Strips, 55--95~mm                 & 117 & 0.348 & 831 & 66  & 1.03 & 25.3 & 1.6 \\
Half-width strips, 55--75~mm      & 118 & 0.355 & 821 & 69  & 0.87 & 26.8 & 2.3 \\
33 strips, 55--95~mm              & 97  & 0.369 & 467 & 71  & 1.19 & 24.1 & 0.3 \\
60 rods ($\varnothing$4~mm), 57~mm & 103 & 0.383 & 560 & 76  & 0.90 & 26.5 & 1.5 \\
Slotted cylinder, 55--57~mm       & 100 & 0.392 & 465 & 79  & 0.93 & 26.2 & 1.2 \\
\bottomrule
\end{tabular}
\end{table}

\begin{figure}[!htbp]
\centering
\includegraphics[width=\textwidth]{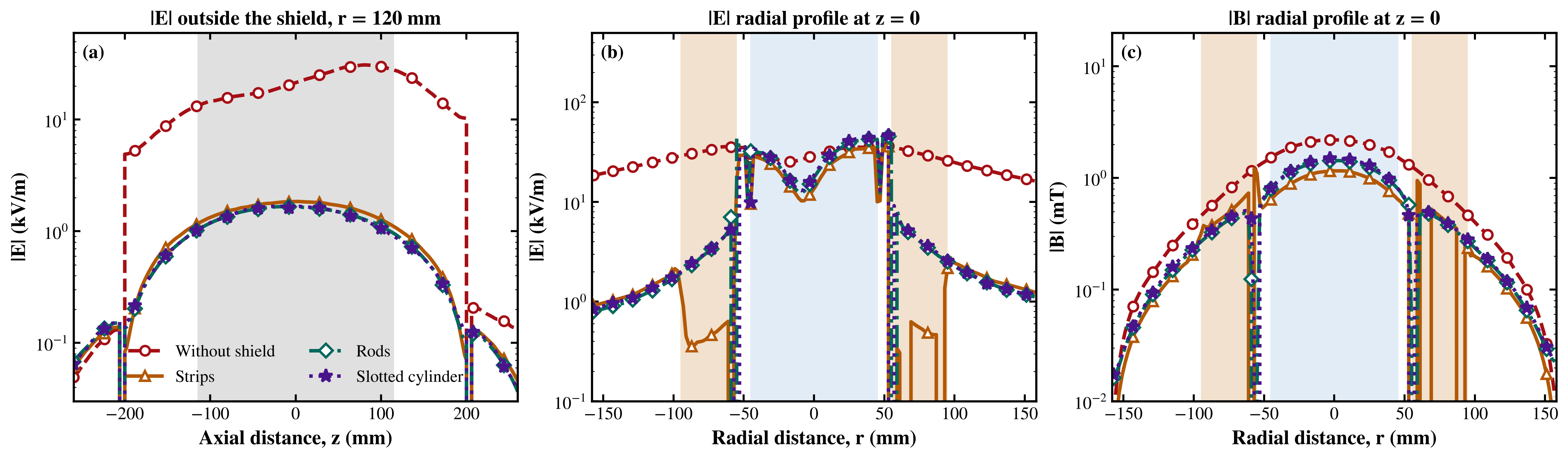}
\caption{Comparison of the three shield geometries at the same inner radius
(55~mm) at 2.5~kW: (a) electric field along $r = 120$~mm outside the shield;
(b) radial electric field and (c) radial magnetic field through the antenna
centre (brown bands: shield region; blue band: quartz tube).}
\label{fig:designs_profiles}
\end{figure}

Figure~\ref{fig:designs_profiles} compares the strips, rods and slotted
cylinder at the same inner radius of 55~mm. Outside the shield the three
geometries give nearly the same field: the mean along $r = 120$~mm is
1.17~kV\,m$^{-1}$ for the strips and 1.04~kV\,m$^{-1}$ for both the rods and
the slotted cylinder. Beyond a few periods of the shield, the far field is
therefore set not by the transparency of the shield but by the RF potential of
its elements. Each element is grounded only at its ends and carries part of the
antenna's return current; its partial inductance~\cite{grover46} gives it a
potential that vanishes at the flanges and peaks near mid-length, the shape
seen along $r = 120$~mm. Inside the tube, however, the strips at $r = 55$~mm
reduce the field per ampere most, as they carry the largest induced currents
(Table~\ref{tab:designs}). The rods and the slotted cylinder transmit
76--79\% of the magnetic field per ampere and dissipate 465--560~W, compared
with 66\% and 831~W for the strips at the same radius, but they leave about
half of the radial lines of sight open, so that criterion~(3) of
Section~\ref{sec:criteria} is not met. The strips are the only geometry that combines
electrostatic screening with full radial coverage, which is why they were
chosen; their loss is reduced by a larger antenna--strip gap, as shown in
Section~\ref{sec:gap}.

\subsection{Strip density and strip width; origin of the strip loss}
\label{sec:density}

\begin{figure}[!htbp]
\centering
\includegraphics[width=\textwidth]{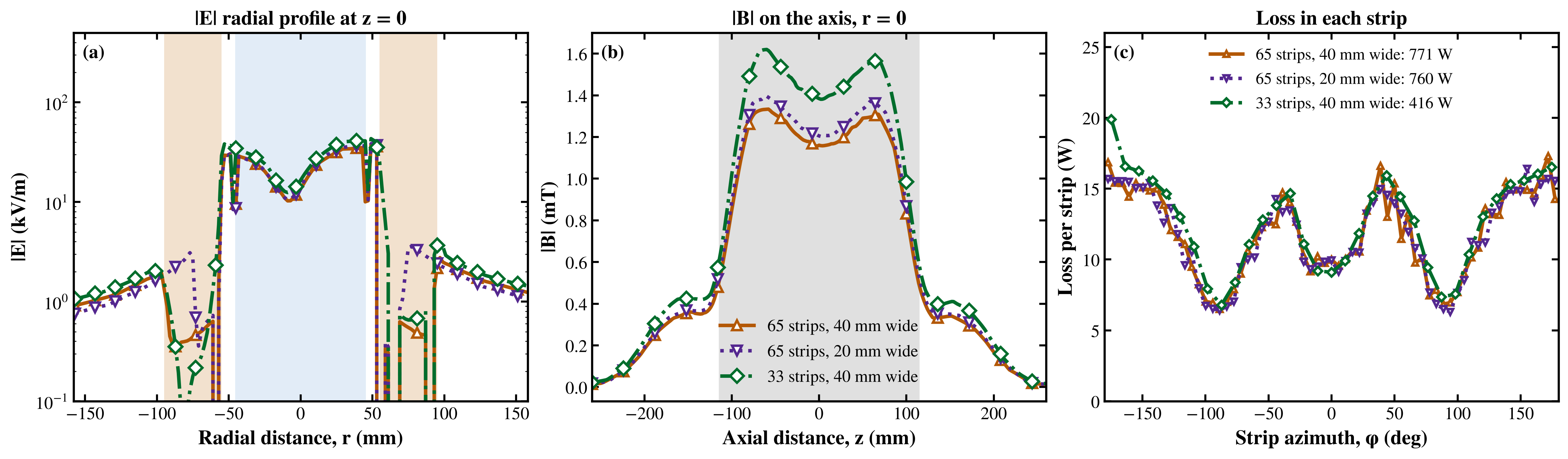}
\caption{Effect of strip density and width (strips starting at $r = 55$~mm,
2.5~kW): (a) radial electric field at $z = 0$; (b) magnetic field on the axis
(grey: antenna span); (c) loss in each strip versus azimuth, with the sum over
the strips in the legend (Table~\ref{tab:designs} gives the loss in the whole
shield assembly).}
\label{fig:density_width}
\end{figure}

To test the sensitivity of the shield to its density, every second strip was
removed (65~$\rightarrow$~33 strips), and to test the role of the width, the
outer half of each strip was removed (Fig.~\ref{fig:density_width},
Table~\ref{tab:designs}). Removing half the strips raises the field outside
the shield by only 16\% (median 1.03~$\rightarrow$~1.19~kV\,m$^{-1}$),
increases the transmitted magnetic field per ampere from 66\% to 71\%, and
lowers the shield loss from 831 to 467~W. Removing the outer half of each
strip changes almost nothing (821~W). Figure~\ref{fig:density_width}(c) shows
the reason: the loss per strip is the same for the full and the half-count
shield, so the total loss scales with the number of strips, and it is the same
for full and half-width strips.

\begin{figure}[!htbp]
\centering
\includegraphics[width=0.7\textwidth]{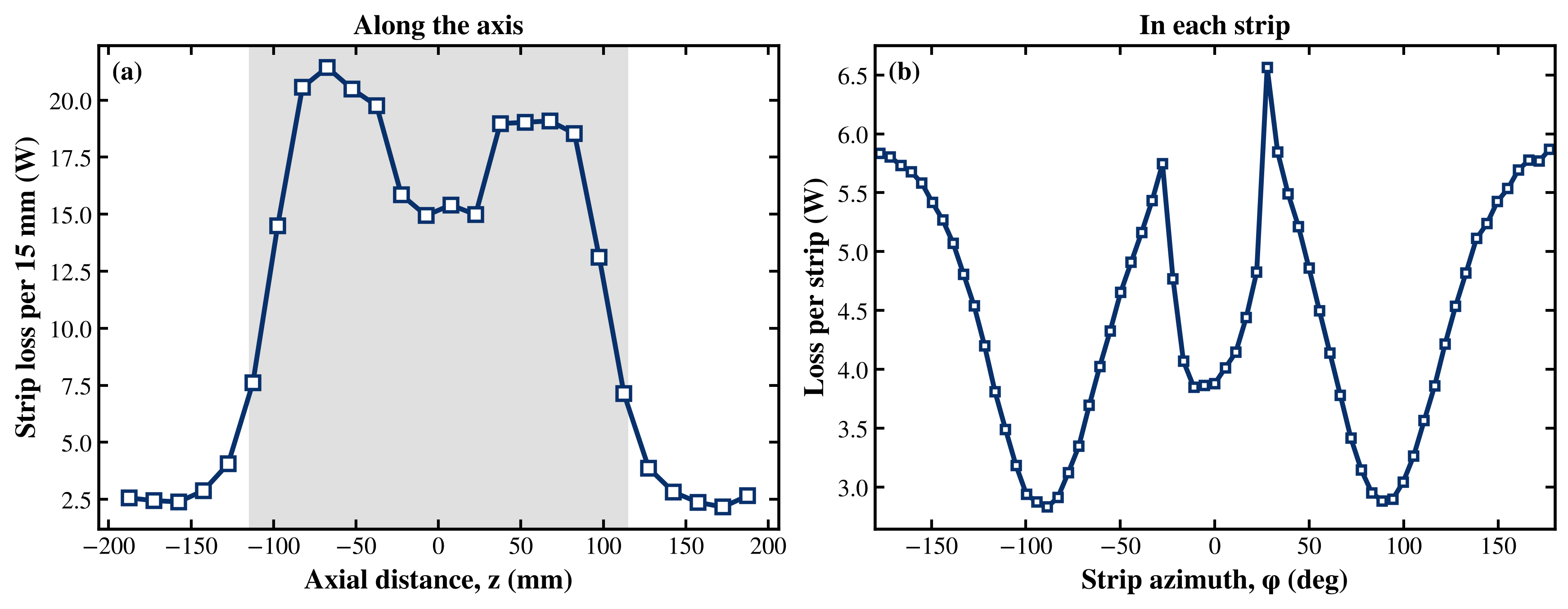}
\caption{Loss in the strip shield ($r = 65$--95~mm) in vacuum at 2.5~kW:
(a) along the axis (grey: antenna span); (b) in each strip versus azimuth.}
\label{fig:striploss}
\end{figure}

Figure~\ref{fig:striploss} shows where the strips at $r = 65$--95~mm dissipate. The loss is concentrated on the inner edge of each strip and under the antenna: 76\% of the strip loss is at $r < 80$~mm and 89\% lies within the antenna span, with maxima under the end rings. This pattern identifies the mechanism. The strips are thin plates standing across the azimuthal direction, so the antenna's magnetic field meets their faces and must pass through the narrow gaps between them. To guide the field through the gaps, each strip
carries equal and opposite surface currents on its two faces. These face currents cancel in the net current of the strip but still dissipate. With a surface current density equal to the tangential magnetic field,
$|K| \approx |H_t|$, the loss in the shield is
\begin{equation}
P_{\mathrm{sh}} \approx \frac{R_s}{2} \sum_{\mathrm{strips}} \int_{\mathrm{faces}} |H_t|^2 \, dA ,
\label{eq:Psh}
\end{equation}
so it is set by the field on the strip faces, which is largest on the inner
edges under the antenna and falls rapidly with distance from the antenna.

\begin{figure}[!htbp]
\centering
\includegraphics[width=0.45\textwidth]{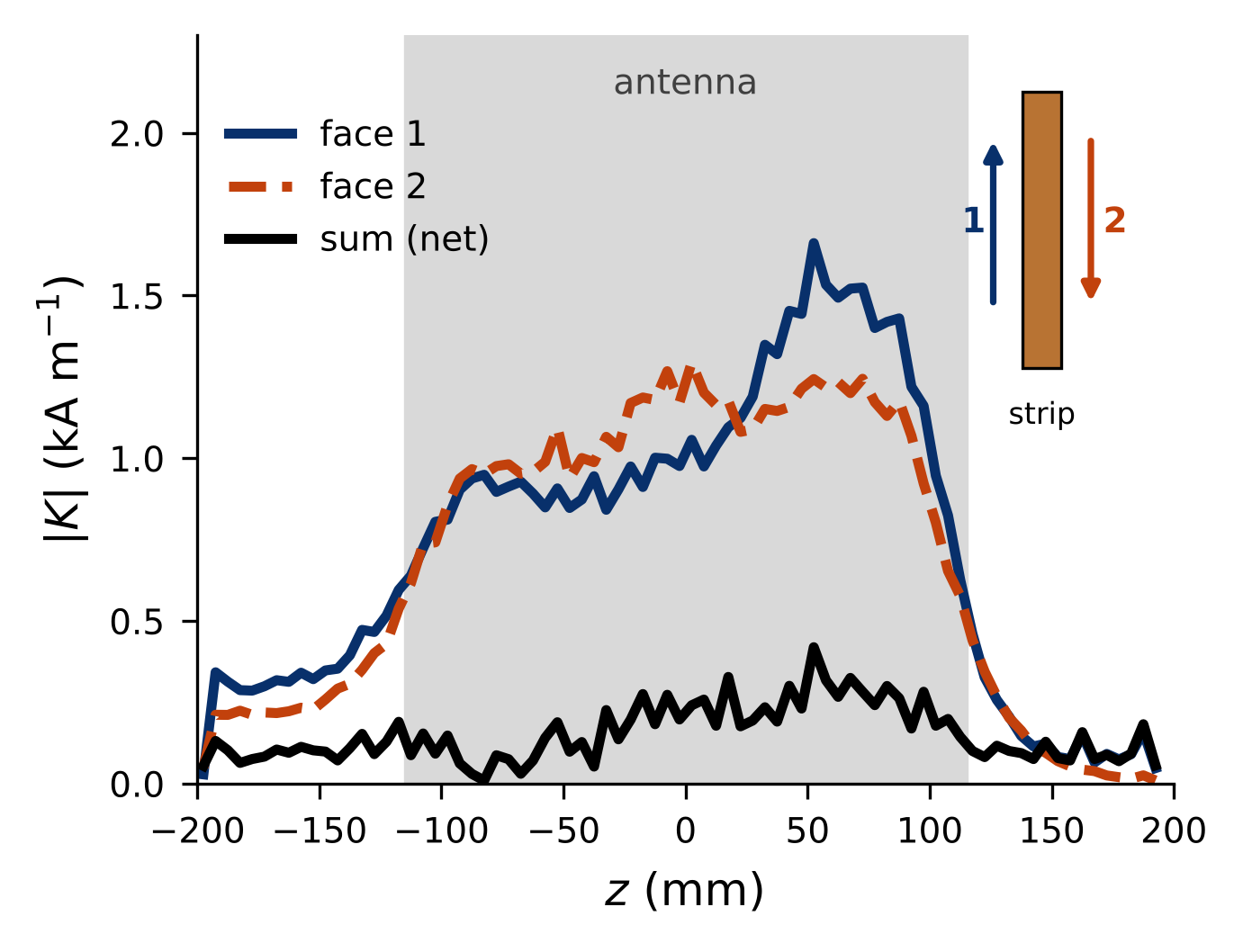}
\vspace{-2mm}
\caption{Surface current density on the two side faces of one strip and
their sum (vacuum, 2.5~kW; grey: antenna span).}
\label{fig:facecurrents}
\end{figure}

\begin{figure}[!h]
\centering
\includegraphics[width=0.75\textwidth]{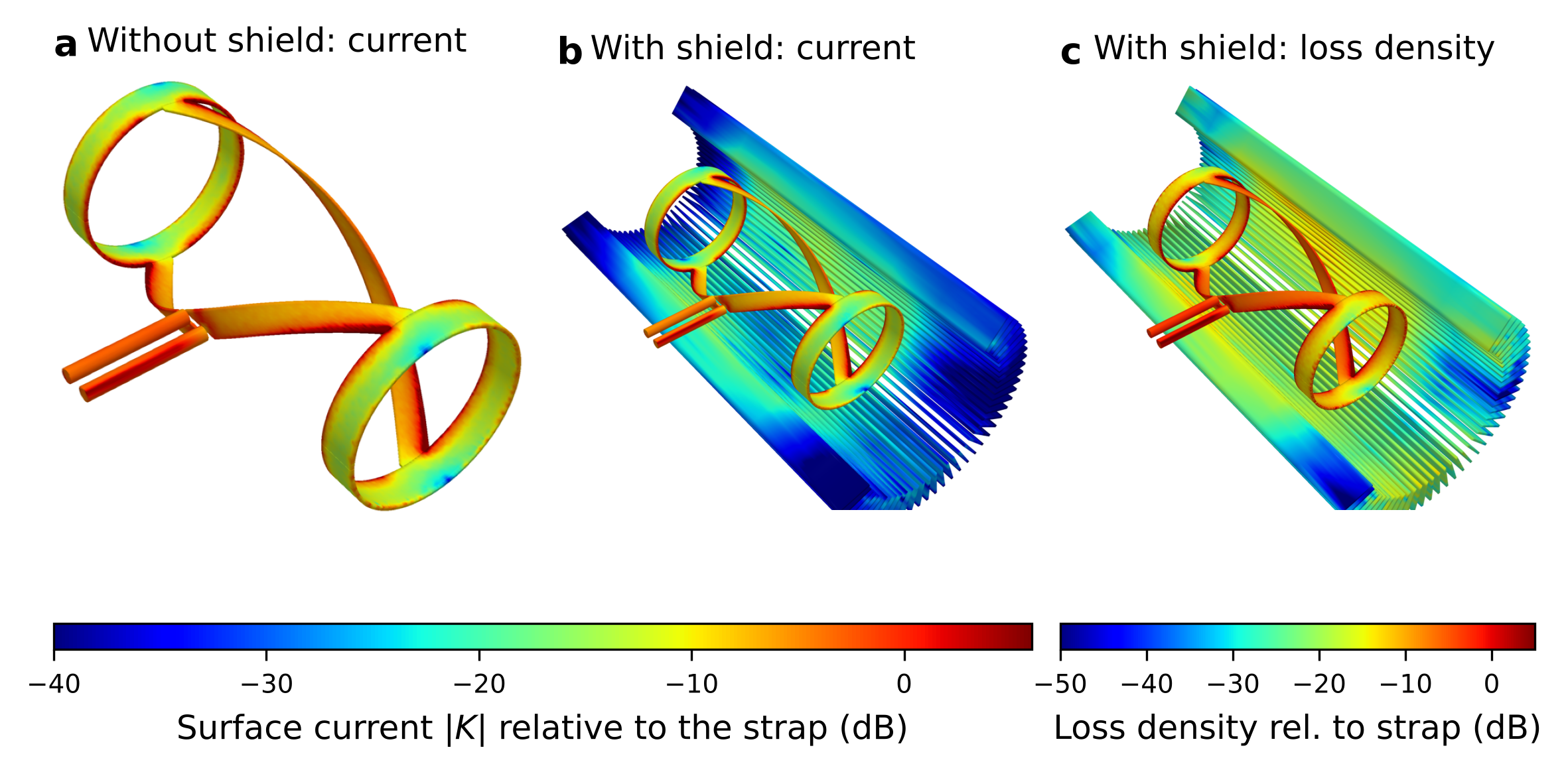}
\caption{Surface current density (a) without and (b) with the shield, and
(c) loss density on the strips (vacuum; dB relative to the antenna strap).}
\label{fig:current3d}
\end{figure}

The simulated surface currents confirm this mechanism. On each strip, the
currents on the two faces are nearly equal and flow in opposite directions
(median phase difference $179.9^\circ$ over 61 strips), so the net strip
current is only about 10\% of either face current
(Fig.~\ref{fig:facecurrents}). Over the whole shield, the strip currents and
the loss are concentrated under the end rings and the straps and fall by more
than 20~dB away from the antenna (Fig.~\ref{fig:current3d}).

Equation~(\ref{eq:Psh}) explains the simulated trends: the loss is
proportional to the number of strips, nearly halving when every second strip
is removed; it is insensitive to the outer part of each strip, where $H_t$ is
small; and it decreases strongly as the antenna--strip gap increases
(Section~\ref{sec:gap}). It also predicts that insulating one end of the
strips from the flange would not reduce this loss, since the face currents do
not depend on a net current path. These face currents are absent from models
that treat the shield as a thin sheet carrying only a net current; a
two-dimensional boundary-element calculation of the cross-section with zero
net strip current reproduces the large loss, in agreement with CST. Large
Joule losses in the Faraday shields of RF ion sources have been reported
before~\cite{fantz09,jain18,zielke21,zielke22,lopezbruna24}; the present results show where
they arise in a strip shield and which parameters control them.

\subsection{Effect of the antenna–strip gap}
\label{sec:gap}
\begin{figure}[!h]
\centering
\includegraphics[width=1.00\textwidth]{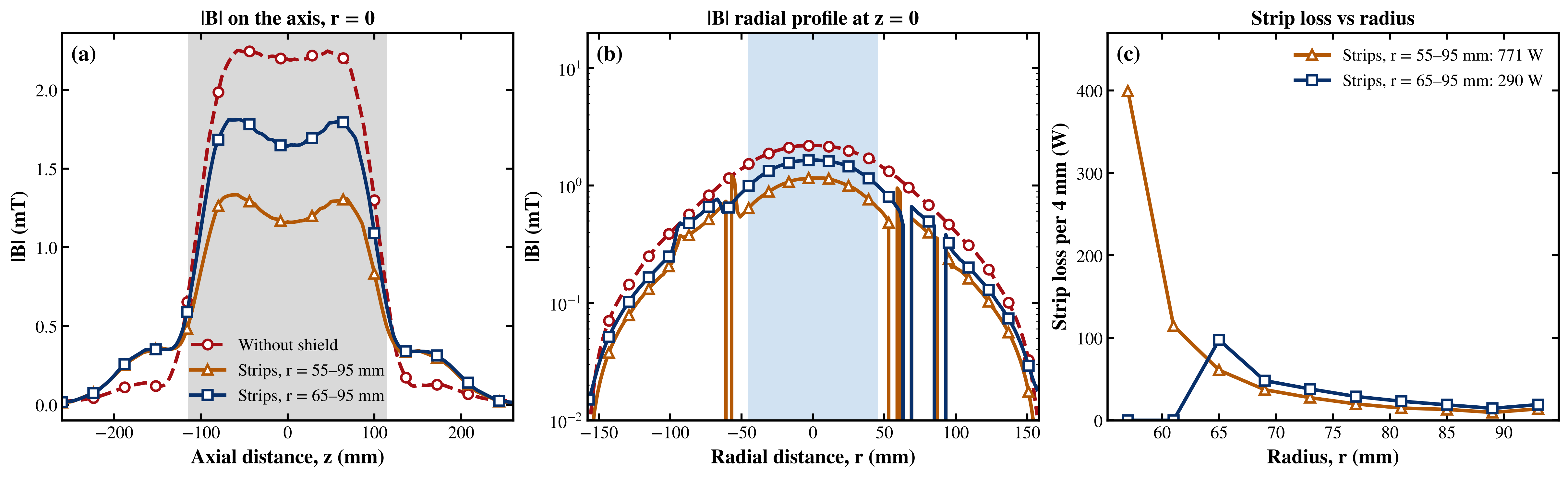}
\caption{Effect of the antenna–strip gap in vacuum at 2.5 kW: (a) magnetic field on the axis; (b) radial magnetic field at z = 0; (c) strip loss versus radius, for no shield and strips at r = 55–95 mm and r = 65–95 mm.}
\label{fig:14}
\end{figure}

The loss is set by the antenna field at the inner strip edges, so the distance between antenna and strips is the most effective design parameter.
Figure~\ref{fig:14} and Table~\ref{tab:gap} compare the shield at $r = 65$--95~mm (gap 15.35~mm to the antenna surface) with the same strips extended to $r = 55$~mm (gap 5.35~mm). Moving the inner edge from 55 to
65~mm lowers the strip loss in vacuum by 62\% ($831 \rightarrow 312$~W), raises the magnetic field per ampere on the axis from 66\% to 79\% of the
unshielded value and the antenna inductance from 0.348 to 0.387~$\mu$H, and leaves the screening essentially unchanged (24 versus 25~dB, with no point
outside above the threshold). With plasma the effect is larger: the plasma resistance more than doubles ($0.42 \rightarrow 0.97$~$\Omega$), since strips
close to the antenna carry image currents that cancel part of the antenna field before it reaches the plasma. With the measured 0.80~$\Omega$ circuit
loss of Section~\ref{sec:antenna}, this raises the fraction of the power absorbed by the plasma from 34\% to 55\%. Even at the larger gap, the strips reduce the plasma resistance only slightly, from 1.03~$\Omega$ without the shield to 0.97~$\Omega$ (6\%), while
lowering the electric field outside by 30~dB (Table~\ref{tab:gap}); with a magnetized plasma the reduction falls to 1.3\% (Section~\ref{sec:magplasma}). The price of the larger gap is the partial opacity discussed in Section~\ref{sec:geometry}.

\begin{table}[!h]
\centering
\caption{Effect of the antenna--strip gap (CST, 2.5~kW). Plasma: uniform,
unmagnetized, $n_e = 10^{19}$~m$^{-3}$; --: not evaluated.}
\label{tab:gap}
\small
\setlength{\tabcolsep}{4pt}
\begin{tabular}{lccc}
\toprule
 & No shield & Strips 55--95~mm & Strips 65--95~mm \\
\midrule
\multicolumn{4}{l}{\textit{Vacuum}} \\
Strip loss & 0 & 831~W (33\%) & 312~W (12\%) \\
$B$ on axis per ampere & 100\% & 66\% & 79\% \\
Antenna inductance ($\mu$H) & 0.413 & 0.348 & 0.387 \\
$|E|$ outside, median (kV/m) & 19 & 1.03 (25~dB) & 1.19 (24~dB) \\
Region III above 3~kV/m & 99\% & 0\% & 0\% \\
Radial lines blocked (strips crossed) & 0\% & 100\% (2.4) & 80\% (1.1) \\
\midrule
\multicolumn{4}{l}{\textit{Plasma, $B = 0$}} \\
Plasma resistance $R_p$ ($\Omega$) & 1.03 & 0.42 & 0.97 \\
Power into plasma, ideal metals & 93.6\% & 84.4\% & 93.3\% \\
Power into plasma, 0.80~$\Omega$ circuit & 56\% & 34\% & 55\% \\
Strip loss & 0 & 28.5~W (1.1\%) & 2.4~W (0.1\%) \\
$|E|$ at $r = 120$~mm (kV/m) & 3.6 & -- & 0.11 \\
\bottomrule
\end{tabular}
\end{table}

\subsection{Shield with a magnetized plasma}
\label{sec:magplasma}

\begin{figure}[!h]
\centering
\includegraphics[width=\textwidth]{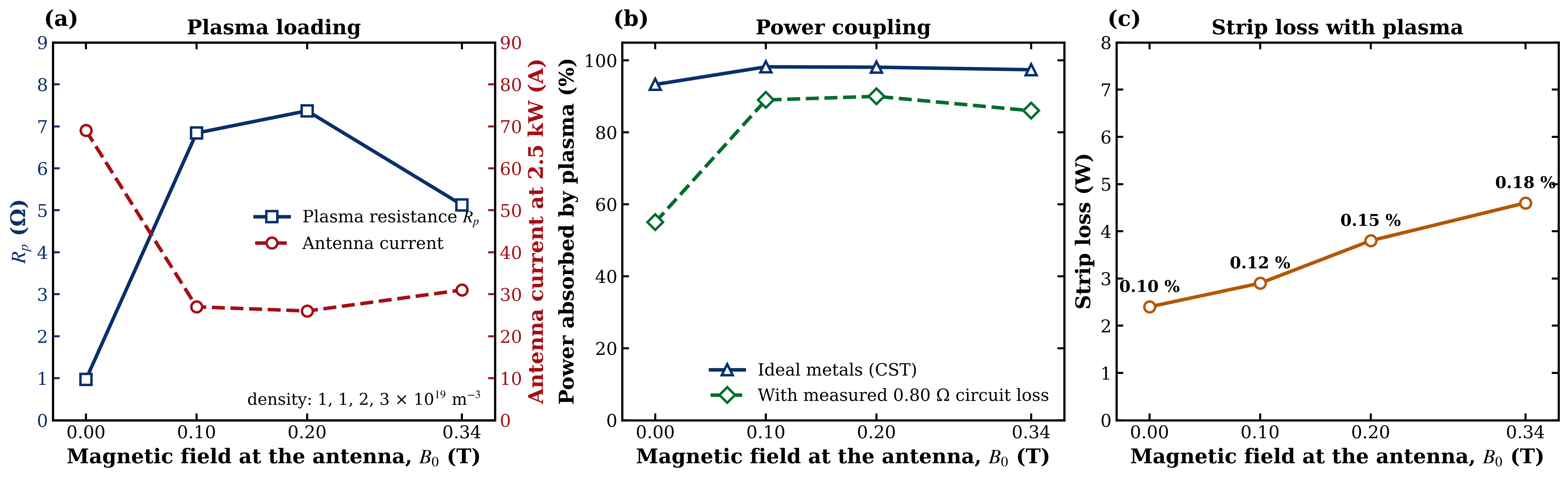}
\caption{Strip shield with plasma versus the magnetic field at the antenna:
(a) plasma resistance and antenna current at 2.5~kW; (b) fraction of the
power absorbed by the plasma with ideal metals and with the 0.80~$\Omega$
circuit loss; (c) strip loss (labels: fraction of the input power).}
\label{fig:magloading}
\end{figure}

The shield at $r = 65$--95~mm was simulated with a magnetized plasma at the
fields available at the antenna in APPEL (0.10, 0.20 and 0.34~T, for coil
currents of 211, 421 and 720~A), with the density increased with the field as
required by Eq.~(\ref{eq:dispersion}). Table~\ref{tab:magplasma} and
Fig.~\ref{fig:magloading} compare these cases with the unmagnetized plasma.

\begin{table}[!h]
\centering
\caption{Strip shield ($r = 65$--95~mm) with plasma at 13.56~MHz and 2.5~kW
(CST), without and with the axial magnetic field, and the 0.20~T case with
the strips removed.}
\label{tab:magplasma}
\footnotesize
\setlength{\tabcolsep}{3pt}
\begin{tabular}{lccccc}
\toprule
 & \multicolumn{4}{c}{With strip shield} & No shield \\
\cmidrule(lr){2-5}\cmidrule(lr){6-6}
 & $B = 0$ & 0.10~T & 0.20~T & 0.34~T & 0.20~T \\
 & $10^{19}$~m$^{-3}$ & $10^{19}$~m$^{-3}$ & $2\times10^{19}$~m$^{-3}$ & $3\times10^{19}$~m$^{-3}$ & $2\times10^{19}$~m$^{-3}$ \\
\midrule
Plasma resistance $R_p$ ($\Omega$) & 0.97 & 6.84 & 7.37 & 5.13 & 7.27 \\
Power into plasma, ideal metals & 93.3\% & 98.2\% & 98.1\% & 97.4\% & 98.2\% \\
Power into plasma, 0.80~$\Omega$ circuit & 55\% & 89\% & 90\% & 86\% & 90\% \\
Antenna current (A) & 69 & 27 & 26 & 31 & 26 \\
Strip loss (W) & 2.4 & 2.9 & 3.8 & 4.6 & -- \\
$|E|$ at $r = 120$~mm (kV/m) & 0.06 & 0.04 & 0.06 & 0.06 & 1.9$^{a}$ \\
Axial power flow, $+z$ (W) & 0 & 807 & 953 & 958 & 981 \\
Axial power flow, $-z$ (W) & 0 & 495 & 559 & 580 & 564 \\
Power carried along the column & 0\% & 52\% & 60\% & 62\% & 62\% \\
\bottomrule
\multicolumn{6}{l}{\scriptsize $^{a}$Evaluated on the same cross-sections as 0.08~kV/m with the shield (27~dB).}
\end{tabular}
\end{table}

\textbf{Power transfer efficiency.} The antenna system is a series circuit in
which the plasma resistance $R_p$ competes with the resistances of the
antenna and feed ($R_{\mathrm{ant}}$), the shield ($R_{\mathrm{sh}}$) and the
external circuit ($R_c$). The fraction of the delivered power absorbed by the
plasma is~\cite{hopwood94,suzuki98,zielke21}
\begin{equation}
\eta = \frac{R_p}{R_p + R_{\mathrm{ant}} + R_{\mathrm{sh}} + R_c}.
\label{eq:eta}
\end{equation}
With the measured circuit loss $R_c = 0.80$~$\Omega$, Eq.~(\ref{eq:eta})
gives the second efficiency row of Table~\ref{tab:magplasma}.

\textbf{Strip loss after ignition.} With plasma the strips absorb less than
0.2\% of the power (2--5~W). The antenna, the plasma and the strips are
driven by the same RF current, and each dissipates $\tfrac{1}{2}I^2R$.
Without plasma the only resistance is that of the metal (about 0.09~$\Omega$),
so the generator drives a large current (about 240~A at 2.5~kW) and the
strips absorb 12\% of the power. Once the plasma loads the antenna, the same
power flows at a much smaller current (26--31~A with field), and the strip
loss falls with the square of the current. The large strip loss of
Section~\ref{sec:designs} is therefore limited to the pre-ignition phase.

\begin{figure}[!h]
\centering
\includegraphics[width=\textwidth]{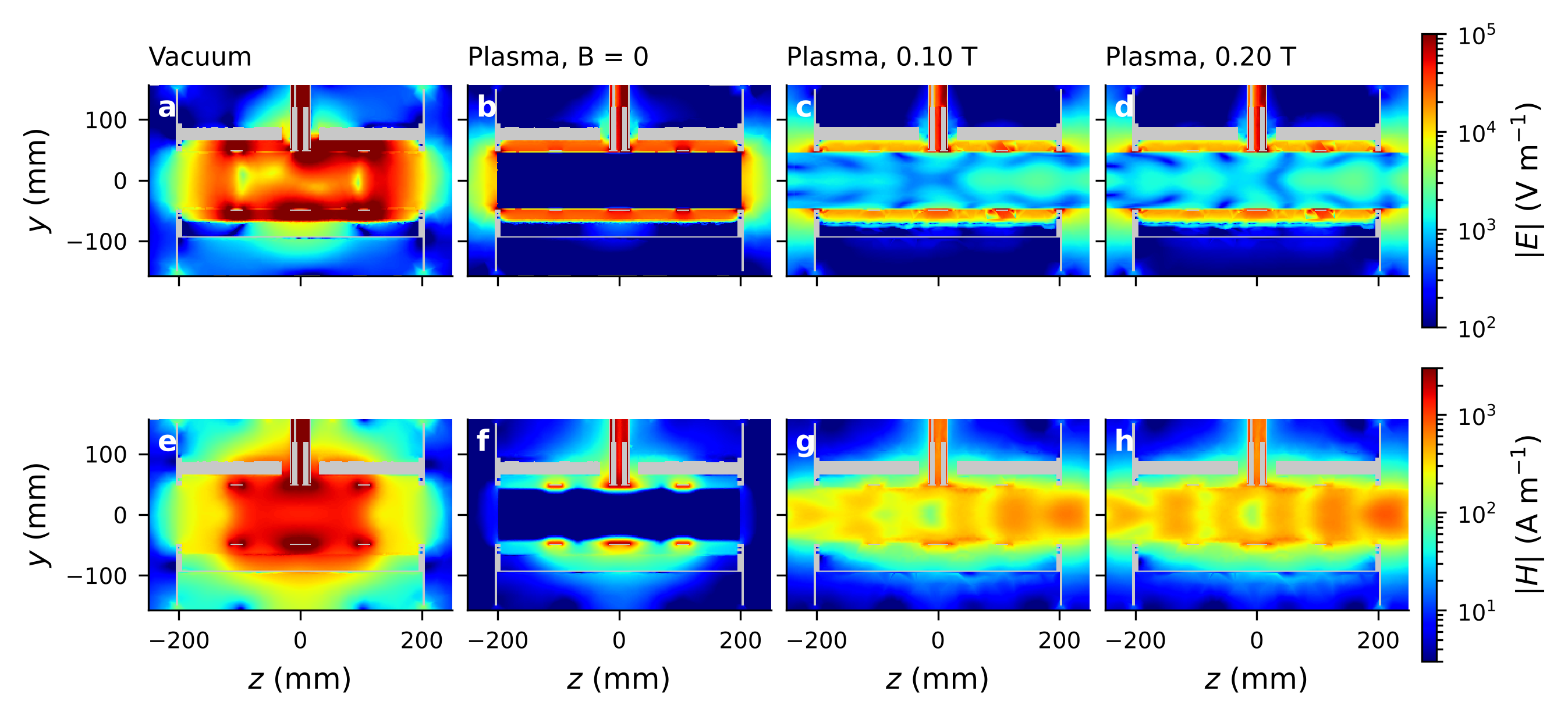}
\caption{Simulated $|E|$ (top) and $|H|$ (bottom) on the plane through the
antenna axis and feed at 2.5~kW: (a,e) vacuum; (b,f) plasma, $B = 0$,
$n_e = 10^{19}$~m$^{-3}$; (c,g) 0.10~T, $10^{19}$~m$^{-3}$; (d,h) 0.20~T,
$2\times10^{19}$~m$^{-3}$. Grey: metal.}
\label{fig:plasmaEH}
\end{figure}

\begin{figure}[!h]
\centering
\includegraphics[width=0.9\textwidth]{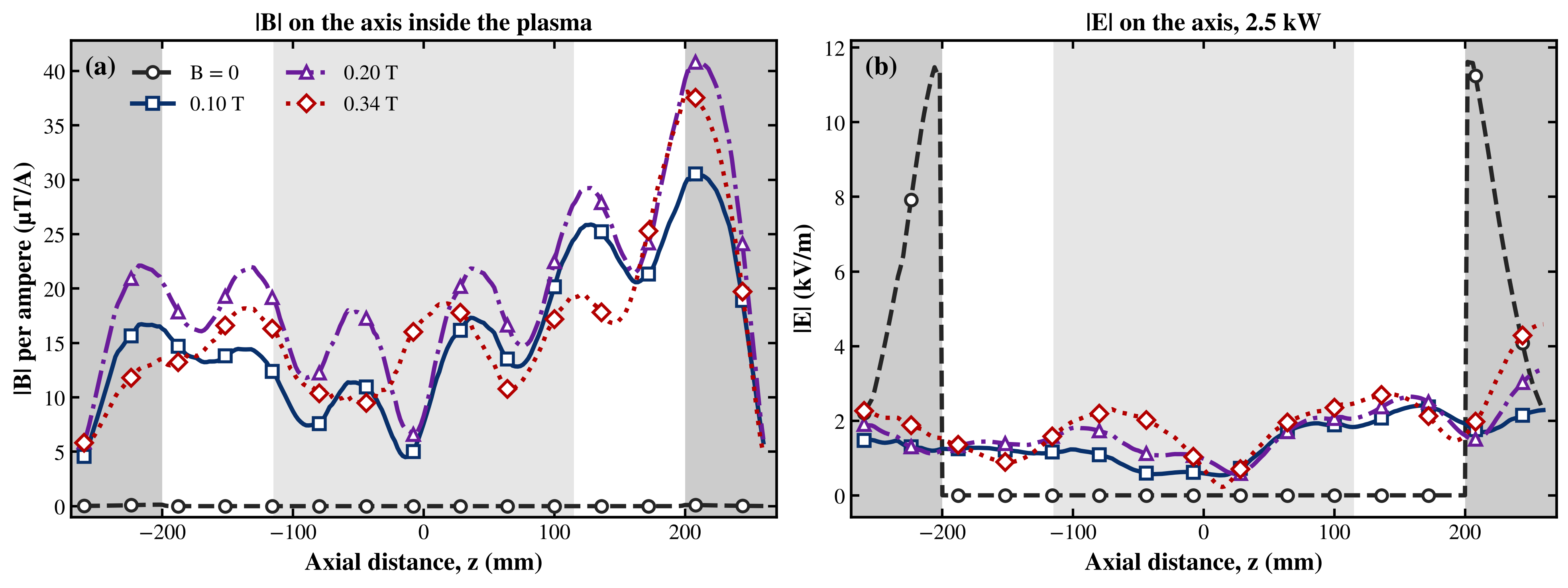}
\caption{RF fields on the axis with plasma and the strip shield (2.5~kW):
(a) magnetic field per ampere of antenna current; (b) electric field. Light
grey: antenna span; dark grey: absorbing plasma ends.}
\label{fig:magaxial}
\end{figure}

\textbf{Plasma loading.} The magnetic field raises the plasma resistance about seven-fold, from 0.97~$\Omega$ to 6.8--7.4~$\Omega$ (highest at 0.2~T and $2\times10^{19}$~m$^{-3}$), an increase explained by the field maps in Fig.~\ref{fig:plasmaEH}. In the unmagnetized plasma ($n_e = 10^{19}$~m$^{-3}$,
$\omega_{pe} \approx 1.8\times10^{11}$~s$^{-1} \gg \omega$), the permittivity
is large and negative, so the field is confined to an edge layer of the order
of the skin depth $c/\omega_{pe} \approx 1.7$~mm. With an axial field of
0.10--0.20~T, the field penetrates the whole column (about 1~kV\,m$^{-1}$ and
300~A\,m$^{-1}$ on the axis) and forms an axial pattern that extends beyond
the antenna (Figs.~\ref{fig:plasmaEH} and~\ref{fig:magaxial}), consistent
with the propagation of a helicon wave. The non-monotonic dependence on field
agrees with helicon theory, in which the coupling peaks when
Eq.~(\ref{eq:dispersion}) is satisfied for the dominant $k_\parallel$ of the
antenna~\cite{chen96,ac98,chenG06}. With the measured circuit loss, the field
raises the fraction of the power reaching the plasma from 55\% to 86--90\%.
The electric field outside the shield stays at about 0.05~kV\,m$^{-1}$ in all
cases, so the screening is preserved with plasma.

\textbf{Power carried by the wave.} The power flowing along the column is
obtained by integrating the axial Poynting vector over the plasma
cross-section ($r < a$) at the ends of the antenna ($z = \pm115$~mm),
\begin{equation}
P_z = \int_{r<a} \tfrac{1}{2}\,\mathrm{Re}\left(\mathbf{E}\times\mathbf{H}^*\right)\cdot\hat{\mathbf{z}}\; dA .
\label{eq:Pz}
\end{equation}
In vacuum and with the unmagnetized plasma, $P_z \approx 0$: in vacuum the
power is dissipated in the metal, and with the unmagnetized plasma it is
absorbed locally, at the plasma edge under the antenna. With 0.10--0.34~T,
52--62\% of the input power leaves the antenna region as a wave guided along
the column (Table~\ref{tab:magplasma}), and the power carried towards $+z$ is
about 1.7 times that towards $-z$, consistent with the preferential launching
of the $m = 1$ mode in one direction by the half-helix antenna. The power
deposited in the absorbing end sections is therefore power carried away by
the wave; it represents the power transported into the long APPEL column
beyond the source region, not a loss of the antenna.

\textbf{Effect of the shield with plasma.} To isolate the effect of the
strips, the 0.20~T case was repeated with the strips removed and everything
else unchanged (Table~\ref{tab:magplasma}). The plasma resistance changes by
only 1.3\% (7.37 versus 7.27~$\Omega$), the fraction of the power absorbed by
the plasma (98\%) and the power carried along the column (60--62\%) are the
same within the numerical accuracy, and the strips absorb only 3.8~W. The
electric field outside the strips, however, falls from 1.9 to
0.08~kV\,m$^{-1}$ at $r = 120$~mm, a screening of 27~dB, comparable to the
24~dB obtained in vacuum. With a magnetized plasma, the shield therefore
removes the high RF potential from the surrounding vessel at no measurable
cost in power coupling.

\textbf{Numerical accuracy.} The vacuum and unmagnetized cases used adaptive
mesh refinement. The magnetized runs used a single pass of second-order
elements on the initial mesh, to keep the run time below one day. At 0.1~T,
a run with five adaptive passes gave $R = 6.70$~$\Omega$, within 4\% of the
single-pass value (6.96~$\Omega$). First-order elements underestimate the
resistance with magnetized plasma by about 35\% and were used only as a
check (Appendix~\ref{app:accuracy}).

\subsection{Antenna impedance and matching: measurement and simulation}
\label{sec:impedance_sim}

\textbf{Measured and simulated impedance.} Table~\ref{tab:impedance}
compares the impedance of the fabricated antenna, measured at the feedthrough
(Section~\ref{sec:antenna}), with the impedance computed by CST at the antenna
port. The difference has identifiable causes. The low-frequency inductance
$L_0 = 589$~nH exceeds the simulated 413~nH (antenna with the 0.21~m feed line, port at the feedthrough) by about 180~nH, and the value at
13.56~MHz (623~nH) by 210~nH, as the measurement includes the air-side
connection and the feedthrough, which are not in the model, and the stray
capacitance $C_{\mathrm{st}}$~\cite{kumar26}. The measured resistance
(0.80~$\Omega$) is ten times the simulated 77~m$\Omega$. The model contains
only ideal copper and stainless steel, whereas the measured value also
includes the contact resistances, the dielectric loss in the feedthrough and
the air-side connection, and the enhancement by the stray capacitance~\cite{kumar26}. The measured impedance is therefore used to design the
matching network, and the simulation is used for what it predicts reliably:
the changes of the impedance produced by the shield and by the plasma.

\begin{table}[!htbp]
\centering
\caption{Antenna impedance at 13.56~MHz, measured (at the feedthrough) and
simulated (CST, at the antenna port; $R$ is the total antenna resistance),
and the L-network for a 50~$\Omega$ match. The networks are computed for the
measured impedance with the changes of $R$ and $L$ given by CST relative to
the CST case without shield, which is therefore the reference (--).}
\label{tab:impedance}
\footnotesize
\setlength{\tabcolsep}{3.5pt}
\begin{tabular}{lcccccc}
\toprule
Case & $R$ ($\Omega$) & $L$ (nH) & $Q = \omega L/R$ & $C_s$ (pF) & $C_p$ (nF) & BW$_{-10\,\mathrm{dB}}$ (MHz) \\
\midrule
Measured, in air, no shield & 0.80 & 623 & 66 & 250 & 1.84 & 0.13 \\
CST, no shield, vacuum & 0.077 & 413 & 457 & -- & -- & -- \\
CST, strips 65--95~mm, vacuum & 0.086 & 387 & 384 & 263 & 1.83 & 0.14 \\
CST, strips, plasma, $B = 0$ & 1.04 & 211 & 17 & 431 & 1.21 & 0.43 \\
CST, strips, plasma, 0.10~T & 6.96 & 262 & 3.2 & 517 & 0.53 & 1.8 \\
CST, strips, plasma, 0.20~T & 7.52 & 272 & 3.1 & 509 & 0.50 & 1.9 \\
CST, strips, plasma, 0.34~T & 5.27 & 284 & 4.6 & 442 & 0.61 & 1.3 \\
\bottomrule
\end{tabular}
\end{table}

\textbf{Effect of the shield on the impedance.} The shield adds 9~m$\Omega$
to the resistance and removes 26~nH (6\%) from the inductance in vacuum
(Table~\ref{tab:impedance}); strips at $r = 55$~mm would remove 65~nH. The
inductance change is the image of the induced strip currents and of the
21\% reduction of the magnetic field per ampere (Table~\ref{tab:gap}). It
changes the pre-ignition network only slightly ($C_s$ from 250 to 263~pF),
but it is large enough to be measured: a network-analyser measurement of the
fabricated antenna with and without the shield, at the same reference plane,
would test the simulated ratio
$L_{\mathrm{shield}}/L_{\mathrm{no\,shield}} = 0.94$ directly; the same ratio, 0.944, was obtained independently with the layered model of Ref.~\cite{kumar26}.

\begin{figure}[!htbp]
\centering
\includegraphics[width=0.75\textwidth]{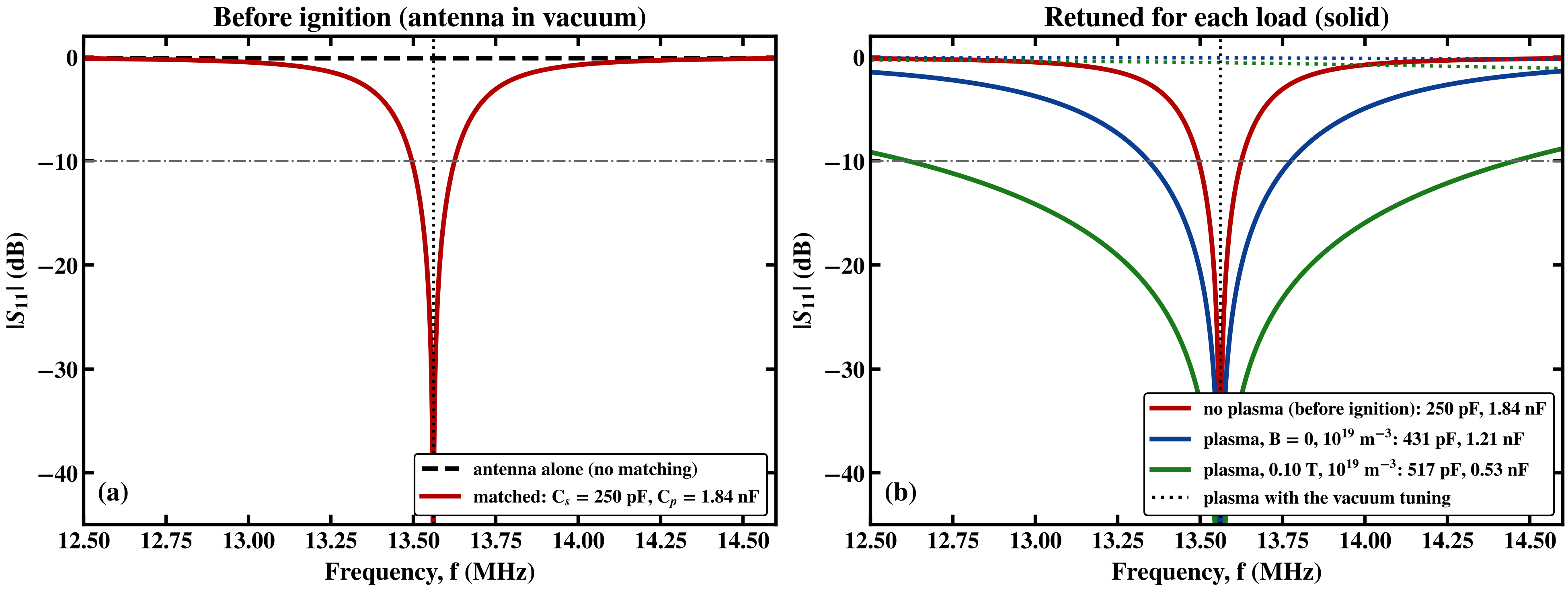}
\caption{Reflection coefficient $|S_{11}|$ at the generator, computed from
the measured antenna impedance: (a) before ignition, antenna alone and with
the L-type matching network (series $C_s$, shunt $C_p$); (b) network retuned
for the antenna before ignition and with plasma at $B = 0$ and 0.1~T (solid),
and the plasma cases with the network tuned before ignition (dotted).
Dash-dotted: $-10$~dB; dotted vertical: 13.56~MHz.}
\label{fig:matching}
\end{figure}

\textbf{Matching network.} For an antenna impedance $Z_A = R + jX$ with
$R < Z_0 = 50$~$\Omega$, the series capacitor $C_s$ next to the antenna
leaves a residual reactance $X_t$ such that the shunt capacitor $C_p$ on the
generator side completes the match:
\begin{equation}
X_t = \sqrt{Z_0 R - R^2}, \qquad \frac{1}{\omega C_s} = X - X_t,
\label{eq:Lmatch1}
\end{equation}
\begin{equation}
\omega C_p = \frac{X_t}{R^2 + X_t^2}.
\label{eq:Lmatch2}
\end{equation}
For the measured antenna impedance these give $C_s = 250$~pF and
$C_p = 1.84$~nF; the automatic L-type tuner used in the experiment (Section~\ref{sec:setup}) settles in this range before ignition.
Figure~\ref{fig:matching} shows the reflection coefficient at the generator
before and after matching. Without the network the antenna reflects almost
all the power ($|S_{11}| \approx -0.1$~dB; the simulated $S_{11}$ at the
antenna port is $-0.02$~dB in vacuum). With the network the match is exact at
13.56~MHz, but narrow: the $-10$~dB bandwidth is 0.13~MHz, of the order of
$f/Q$ for the unloaded antenna. The plasma lowers the inductance and raises
the resistance, so a network tuned before ignition reflects most of the power
once the plasma forms ($|S_{11}| \approx -0.1$~dB at $B = 0$ and $-0.5$~dB at
0.1~T) and must be retuned (Table~\ref{tab:impedance}). With the magnetic
field the loaded $Q$ falls to 3--5 and the bandwidth widens to about 2~MHz,
which makes the matched discharge much less sensitive to small changes of the
plasma.



\textbf{Antenna voltage and the role of the shield.} The impedance also sets
the RF voltage that the shield has to screen. At a given power $P$ the
antenna current is $I = (2P/R)^{1/2}$ and the voltage across the antenna is
$V = I|Z_A|$. Before ignition ($R = 0.80$~$\Omega$) a power of 200~W gives
$I = 22$~A and $V \approx 1.2$~kV (peak), and 2.5~kW gives about 4~kV; this is
the electrostatic source of the field in Fig.~\ref{fig:maps_rz}(a), which the
shield confines. Once the plasma loads the antenna, the same 200~W flows at
15~A and 0.55~kV at $B = 0$, and at about 7~A and 0.3~kV at 0.1--0.2~T. The
plasma loading therefore lowers the antenna voltage from 1.2 to 0.3~kV, and
with it the capacitive field inside the tube. This reduction contributes to
the departure of a magnetized, well-loaded discharge from the capacitive
regime, consistent with the measurements of Section~\ref{sec:experiments}.

\section{Plasma experiments}
\label{sec:experiments}

\subsection{Scope of the experiments and set-up}
\label{sec:setup}

The experiments reported here are the initial plasma tests of the shielded in-vessel helicon antenna source. Their purpose is to demonstrate that the source ignites and sustains a discharge confined to the quartz tube, and to identify the discharge regimes accessible at low RF power (up to 200~W) and moderate magnetic field (up to 0.175~T). A systematic study at higher RF power and magnetic field, with radially and axially resolved diagnostics and a direct comparison with an unshielded antenna, is the subject of the next experimental campaign. The present measurements are therefore used qualitatively, to test the predictions of the simulations.

\begin{figure}[!h]
\centering
\includegraphics[width=0.8\textwidth]{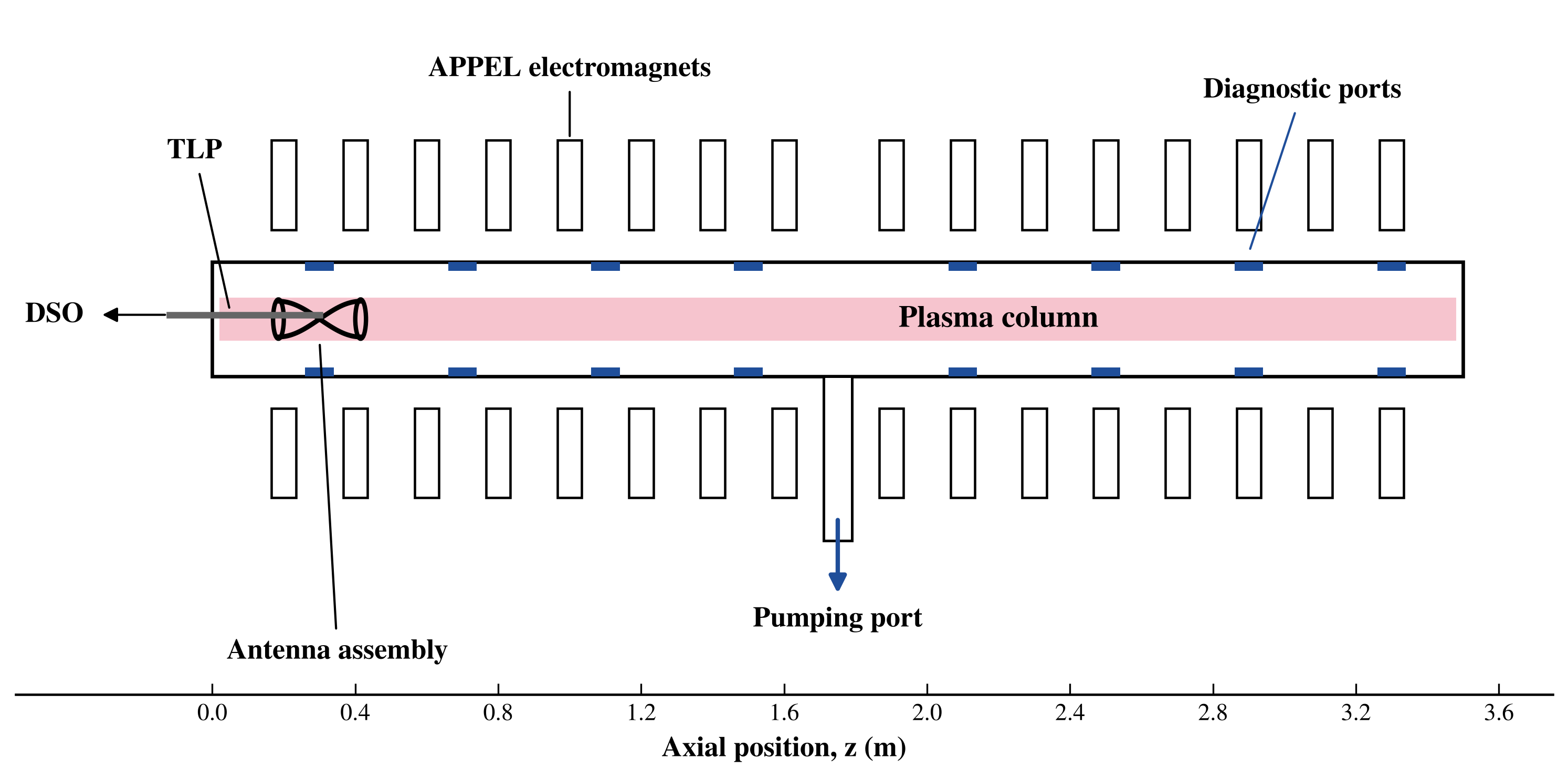}
\caption{Schematic of APPEL with the in-vessel helicon antenna assembly, the electromagnets, the triple Langmuir probe (TLP) and the diagnostic and pumping ports.}
\label{fig:schematic}
\end{figure}

\begin{figure}[!htbp]
\centering
\includegraphics[width=0.85\textwidth]{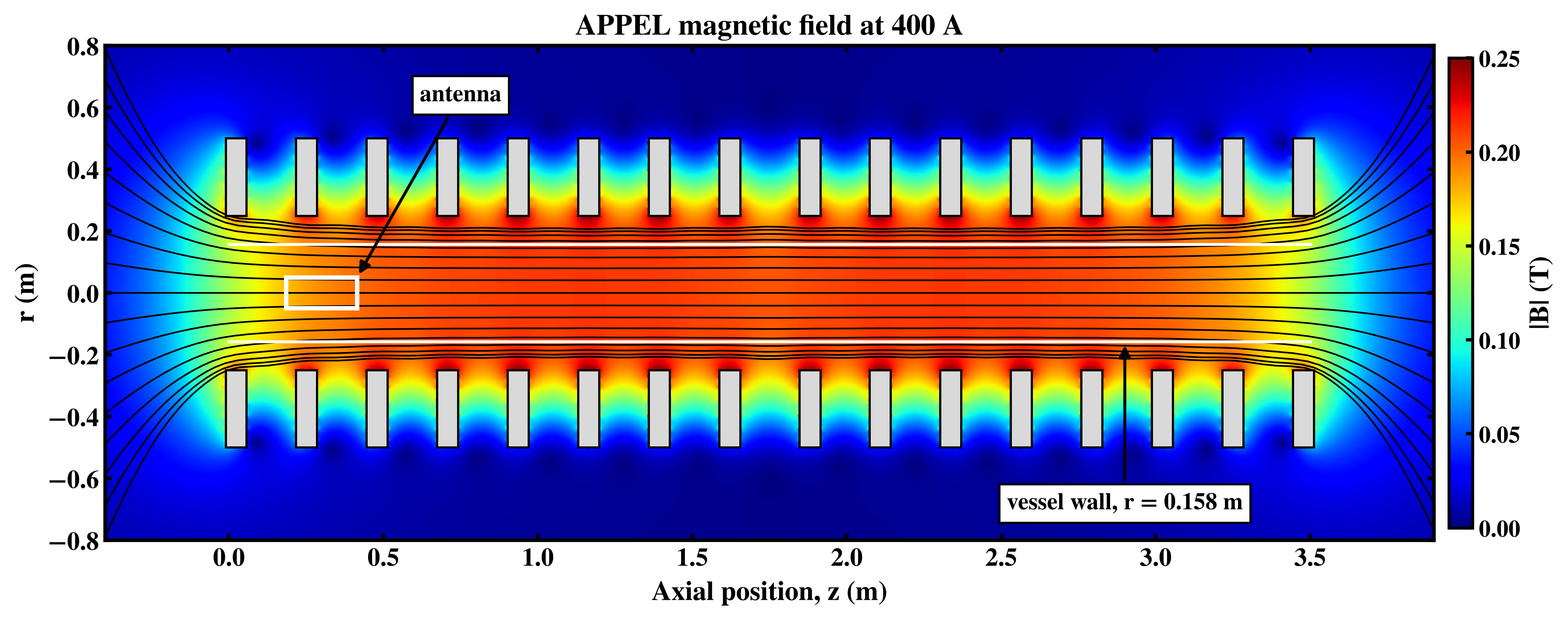}
\caption{Static magnetic field of APPEL at a coil current of 400~A, computed with the coil model fitted to the measured profile. Colour: field amplitude; lines: field lines; grey: the 16 coils; white: vessel wall and antenna position ($z = 0.185$--0.415~m).}
\label{fig:magmap}
\end{figure}

The source with the strip shield ($r = 65$--95~mm) is installed inside the APPEL vessel near the source end (Fig.~\ref{fig:schematic}). The 16 coils produce an axial field that is nearly flat over the central part of the vessel. At the antenna ($z = 0.185$--0.415~m from the source-end flange) the field is 0.475~mT per ampere of coil current, so that 400~A gives 0.19~T at the antenna centre (Fig.~\ref{fig:magmap}), and along the antenna ($z = 0.185$--0.415~m) the field varies from $-7$ to $+4$\% of its central value. The coil model, with the coil spacing fitted to the measured 720~A profile~\cite{patil23}, reproduces the measurement with an rms deviation of 0.027~T, and gives slightly different values from the nominal coil geometry used in Ref.~\cite{kumar26}.

\begin{figure}[!h]
\centering
\includegraphics[width=0.9\textwidth]{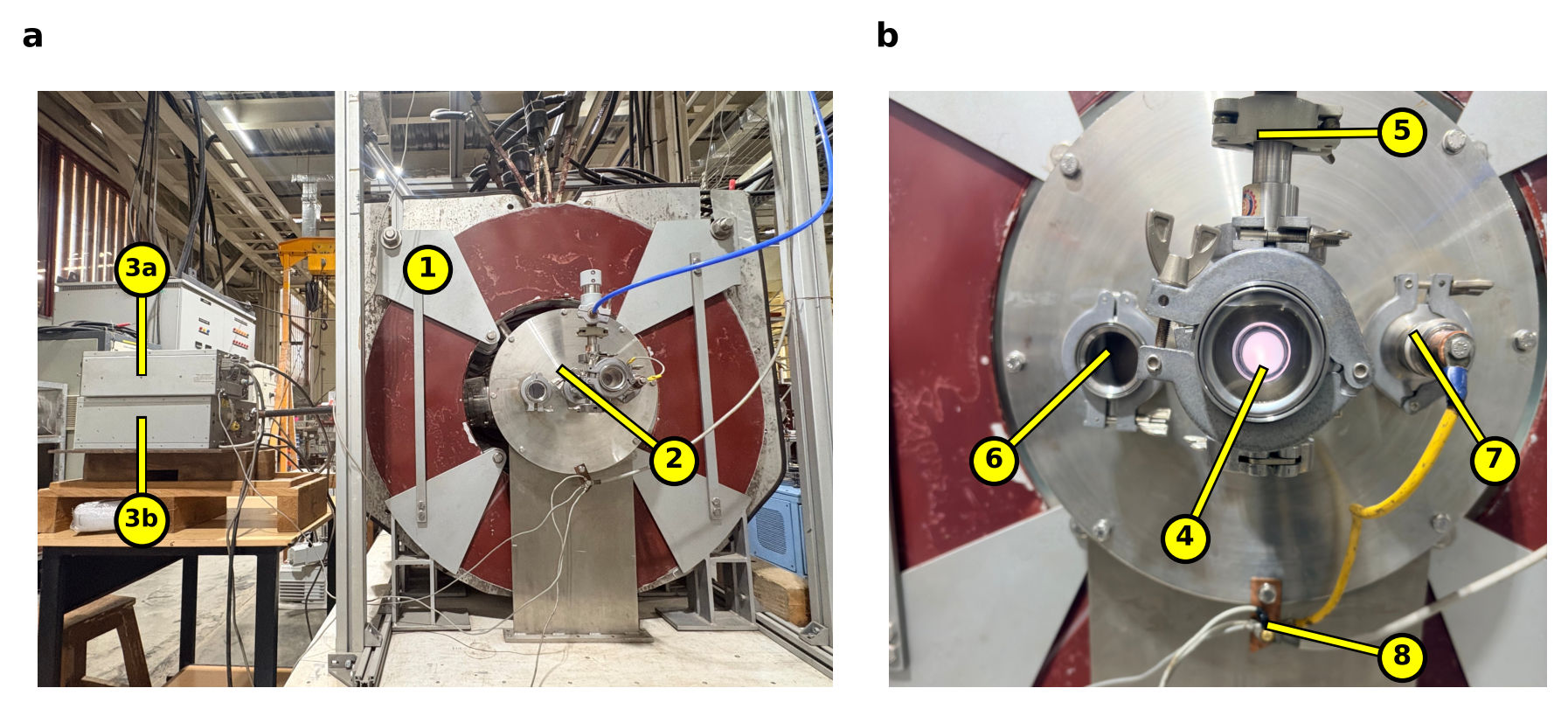}
\caption{Antenna side of APPEL: (a) overall view; (b) end flange during argon operation. 1: APPEL magnetic coil; 2: end flange with the TLP and gas connections; 3a: 13.56~MHz matching network; 3b: 13.56~MHz RF generator; 4: viewport onto the quartz tube; 5: gas feed port; 6: viewport onto the region outside the shield; 7: feedthrough grounding the strip shield; 8: ground terminal connected to the chamber.}
\label{fig:setupphoto}
\end{figure}

Figure~\ref{fig:setupphoto} shows the antenna side of APPEL. The RF power is supplied by a water-cooled 13.56~MHz generator (T\&C Power Conversion AG~1213, maximum {1200}~W) through an automatic L-type matching network (T\&C AIT-600R) mounted above the generator. The forward and reflected powers are read on the generator, and the net power $P_{\rm net} = P_{\rm f} - P_{\rm r}$ is quoted throughout. The RF enters the vessel through a two-pin KF~40 vacuum feedthrough. The strip shield is grounded through single strand separate vacuum feedthrough, and the chamber is connected to the laboratory ground. The vessel is pumped by a turbomolecular pump (Pfeiffer HiPace~{300}) to a base pressure of about {$10^{-5}$}~Pa. 
Argon is introduced through the gas-feed port on the end flange, and the chamber pressure is monitored using a Pfeiffer gauge head connected to a SingleGauge controller. Argon plasmas are generated at pressures of 1.2–2~Pa and net RF powers of 20–200~W, both without an applied magnetic field and with magnetic fields up to 0.175~T.

Plasma parameters were measured with a triple Langmuir probe (TLP)~\cite{chen65,hutchinson02}. The probe enters through the end flange and is inserted along the axis to the antenna centre ($z \approx 0.30$~m) inside the quartz tube. The three cylindrical tungsten tips (diameter 0.25~mm, exposed length 5~mm) were biased by batteries at $\pm40$~V for the $T_e$ and $n_e$ measurements.  The floating-potential scans the bias was removed and all three tips were left floating. The probe signals were recorded on a digital storage oscilloscope (Tektronix TBS2204B). The probe was not RF-compensated~\cite{sudit94}, so the electron temperature in the capacitive regime is likely overestimated.

\subsection{Discharge confinement}
\label{sec:confinement}

Two viewports on the antenna side look into the antenna region (Fig.~\ref{fig:setupphoto}(b)). Viewport~4 looks into the quartz tube and viewport~6 looks into the space outside the shield. During operation viewport~4 shows the argon glow while viewport~6 remains dark, so the discharge is confined to the quartz tube and no plasma forms between the shield and the vessel wall. This agrees with the simulations of Section~\ref{sec:fields}. At 200~W the simulated field outside the shield is about 0.35~kV\,m$^{-1}$, an order of magnitude below the indicative breakdown field of 3~kV\,m$^{-1}$ used in Section~\ref{sec:model}~\cite{lisovskiy98,raizer91}, whereas without the shield it would be about 5~kV\,m$^{-1}$.

\begin{figure}[!h]
\centering
\includegraphics[width=0.8\textwidth]{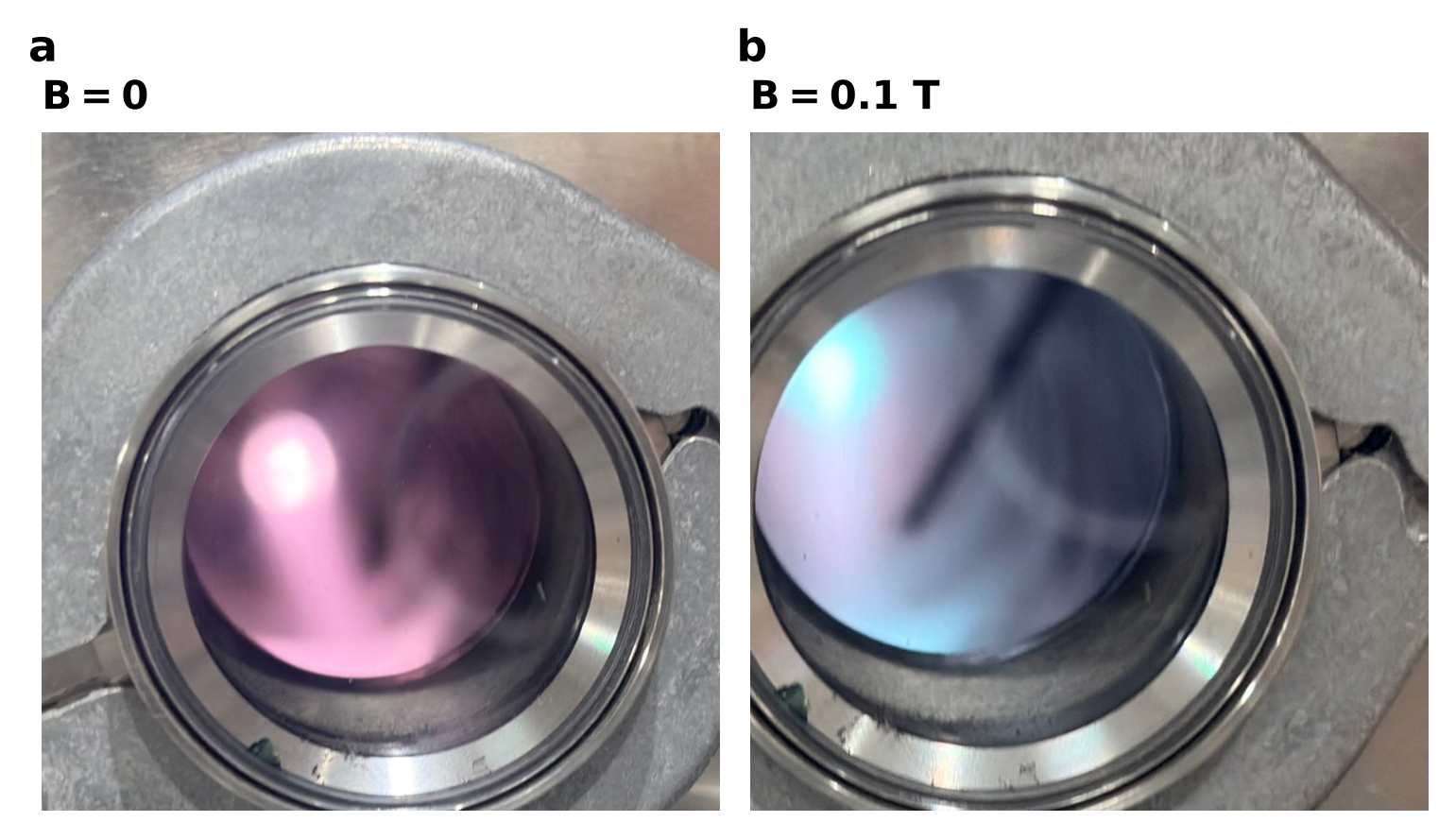}
\caption{Argon discharge viewed along the axis from the end of APPEL opposite the source: (a) $B = 0$; (b) $B = 0.1$~T.}
\label{fig:photos}
\end{figure}

Figure~\ref{fig:photos} shows the discharge viewed along the axis from the end of APPEL opposite the source. The glow is pink without field and blue at 0.1~T. The pink glow is typical of neutral argon (Ar\,I) emission in a low-density discharge, and the blue glow is consistent with argon ion (Ar\,II) emission at higher electron density~\cite{boswell84,chen15}. The photographs were taken with the same camera in automatic mode and give only a qualitative indication, consistent with the probe results of Sections~\ref{sec:capacitive} and~\ref{sec:magop}.

\subsection{Unmagnetized operation: capacitive regime}
\label{sec:capacitive}

\begin{figure}[!h]
\centering
\includegraphics[width=0.97\textwidth]{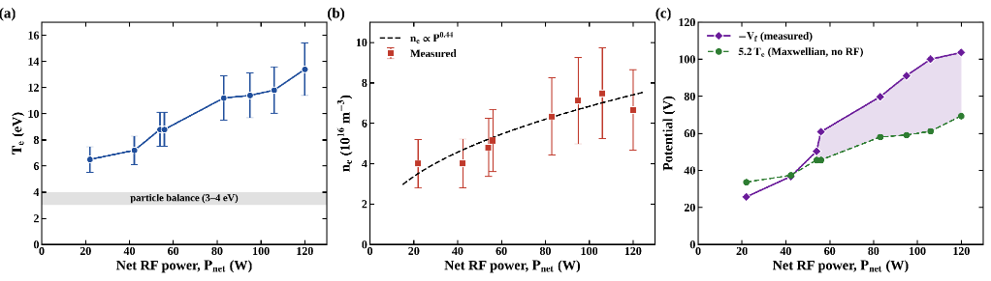}
\caption{Triple-probe power scan with the strip shield (argon, 1.2~Pa, $B = 0$): (a) electron temperature, with the range predicted by particle balance (shaded); (b) electron density with the power-law fit $n_e \propto P^{0.44}$; (c) measured $-V_f$ compared with the Maxwellian floating potential $5.2\,T_e$ (shaded: excess attributed to RF rectification). Error bars: $\pm15$\% ($T_e$), $\pm30$\% ($n_e$).}
\label{fig:tlp_power}
\end{figure}

Figure~\ref{fig:tlp_power} shows the TLP measurements at 1.2~Pa without field. As the net RF power increases from 20 to 120~W, the electron temperature rises from about 6.5 to 13.4~eV and the density from $4\times10^{16}$ to about $7\times10^{16}$~m$^{-3}$, following $n_e \propto P^{0.44}$.The temperature is far above the 3--4~eV expected from particle balance~\cite{lieberman05}. The measured floating potential exceeds the Maxwellian value for argon, $5.2\,T_e/e$, by up to 35~V at the higher powers, even with the plasma potential taken at ground. Both features are characteristic of strong RF potential fluctuations and capacitive (E-mode) heating~\cite{chabert11,kortshagen96}. This is consistent with the simulation. The shield encloses the antenna from the outside and leaves the electric field inside the tube, which at 120~W is still several kV\,m$^{-1}$ at the centre. At these densities the skin depth $c/\omega_{pe} \approx 20$--27~mm is a large fraction of the tube radius, so the plasma does not screen this field, and the field is sufficient to sustain a capacitive discharge.

\subsection{Inductive and magnetized operation}
\label{sec:magop}

\begin{figure}[!h]
\centering
\includegraphics[width=0.85\textwidth]{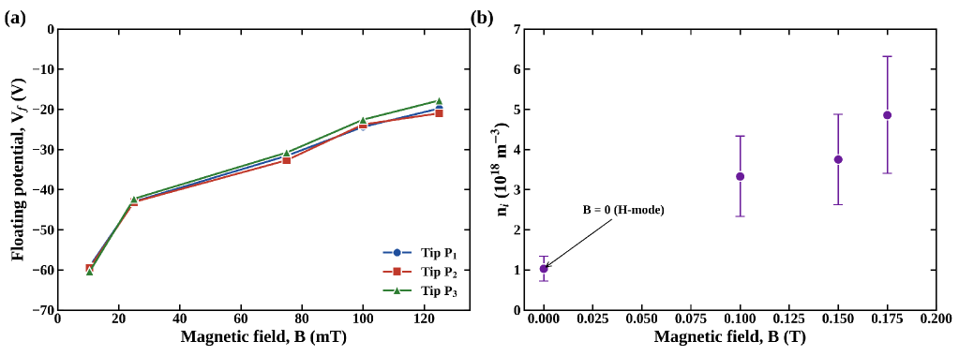}
\caption{Magnetized operation (argon, 2~Pa): (a) floating potentials of the three probe tips versus magnetic field; (b) ion density versus magnetic field at 150~W, with the $B = 0$ H-mode value at 200~W as reference. Error bars: $\pm30$\%.}
\label{fig:magop}
\end{figure}

At 2~Pa and higher power the discharge enters the inductive (H) mode, with a density of $1.0\times10^{18}$~m$^{-3}$ at $B = 0$ (Fig.~\ref{fig:magop}(b)). At this density the wave can propagate once the axial field is applied, and the field is expected to add wave-coupled heating and to reduce the cross-field losses. At 150~W, applying the axial field increases the density from $1.0\times10^{18}$~m$^{-3}$ without field to 3.3, 3.8 and $4.9\times10^{18}$~m$^{-3}$ at 100, 150 and 175~mT, about five times higher at the highest field. Over the same scan, the floating potential rises from about $-60$~V at 10~mT to about $-20$~V at 120~mT, and all three probe tips give the same values (Fig.~\ref{fig:magop}(a)). This is consistent with a lower electron temperature and weaker RF potential fluctuations as the discharge becomes magnetized~\cite{ellingboe96}. Part of the rise may also come from the probe itself. Above about 35~mT the electron Larmor radius (about 0.04~mm at 0.1~T for $T_e \approx 3$~eV) is smaller than the tip radius (0.125~mm), which reduces the electron current to the tips and makes the floating potential less negative~\cite{hutchinson02}. The ion Larmor radius (about 11~mm) remains much larger than the tips, so the ion saturation current and the density are less affected.

\section{Discussion}
\label{sec:discussion}

\textbf{Confinement of the discharge.} The main objective of the shield is met. The simulations show a 24~dB reduction of the electric field outside the shield, with no point in Region~III above the breakdown threshold at 2.5~kW. In the experiments the discharge remained confined to the quartz tube from 20 to 200~W, with and without field. The shield transmits most of the magnetic field and raises the inside-to-outside ratio of the electric field from 1.4 to 10.

\textbf{Mode transitions at low power.} The shield encloses the antenna from the outside, so it does not suppress capacitive coupling to the plasma inside the tube. The low-power discharge at $B = 0$ and 1.2~Pa is indeed capacitive. The role of the shield is to remove the parasitic discharge outside the source, so that the power leaving the antenna is deposited in the intended plasma volume. With the shield, the E--H transition at 2~Pa and the subsequent density increase with field were reached at 200~W or less. A comparison with an unshielded antenna in the same device is needed to quantify how much the shield lowers the transition thresholds. In a conventional helicon source an internal screen was found to hinder the transition to the wave regime at low field~\cite{rauner22}, and this makes such a comparison of interest.

\textbf{Effect of the magnetic field.} The simulated plasma resistance increases about seven-fold between $B = 0$ and 0.2~T. With the measured 0.80~$\Omega$ circuit loss, the fraction of the delivered power absorbed by the plasma rises from 55\% at $B = 0$ to an expected 86--90\% with field, an increase by a factor of about 1.6. The measured central density increases five-fold between $B = 0$ and 0.175~T. Better coupling alone therefore accounts for only part of the density rise, and the remainder is likely due to the reduction of radial losses by the field~\cite{lieberman05}. The simulations use a uniform plasma and the experiment measures the density at one point, so the comparison is qualitative.

\textbf{Design implications.} (i) The strip width has little effect on the loss, since the induced current flows mainly on the side faces of the strips that face the gaps. (ii) The number of strips sets the loss almost proportionally, at little cost in screening. (iii) The antenna--strip gap is the decisive parameter. Moving the strips from 5 to 15~mm from the antenna cuts the vacuum loss by 62\%, increases the transmitted field and more than doubles the plasma loading. (iv) The strip loss matters only before ignition. (v) The far field outside any of the shields is set by the RF potential of the elements and by their ends, not by the transparency. A more compact shield with narrower, more inclined strips, or shorter strips with a lower-inductance return path, would reduce it further. (vi) The feed line is not enclosed by the strip shield and is expected to be the main remaining coupling path between the RF circuit and the vessel, so its grounded copper tube is essential.

\textbf{Limitations.} The simulated plasma is uniform, the bias field is uniform over the antenna, and the long APPEL column is represented by absorbing plasma ends. The metal losses in CST are ideal, and the measured 0.80~$\Omega$ circuit loss is used for the power fractions. The probe was not RF-compensated, the density was measured at one point, and with field the probe tips are larger than the electron Larmor radius, so the floating potential is affected by the probe as well as by the plasma. No unshielded antenna was operated in the experiments. Electrical measurements of the antenna resistance with and without plasma remain to be done and will give a direct test of the predicted loading. The absolute TLP densities should therefore be taken as indicative, and the relative increase with field is the more robust result.

\section{Conclusions}
\label{sec:conclusions}

A Faraday shield of curved copper strips spanning $r = 65$--95~mm was designed for an in-vessel half-helix helicon antenna, analysed with three-dimensional simulations, built and operated in APPEL. The shield reduces the electric field between the shield and the vessel by 24~dB, so that no point there reaches the argon breakdown field, and raises the inside-to-outside ratio of the electric field from 1.4 to 10, while transmitting 79\% of the magnetic field per ampere. Strips, rods and a slotted cylinder at the same radius give nearly the same far field, and only the strips also block the lines of sight, at the price of the highest loss at that radius. Before ignition the shield loss is caused by equal and opposite currents on the side faces of the strips. It is insensitive to the strip width, scales with the number of strips and depends most strongly on the antenna--strip gap. Increasing the gap from 5 to 15~mm cuts the loss by 62\%, to 12\% of the input power, and more than doubles the plasma loading with the same screening. With plasma the strip loss falls below 0.2\% of the input power, and an axial field of 0.1--0.34~T raises the plasma resistance five- to seven-fold, to 5--7~$\Omega$, so that 86--90\% of the power reaches the plasma for the measured circuit loss.
In the experiments the discharge remained confined to the quartz tube at all conditions tested. Without field it is capacitive at low power ($n_e \approx 4$--$7\times10^{16}$~m$^{-3}$ and $T_e \approx 6.5$--13.4~eV, an upper estimate, at 1.2~Pa) and becomes inductive at 2~Pa ($n_e \approx 1\times10^{18}$~m$^{-3}$). Its density increases five-fold, to $4.9\times10^{18}$~m$^{-3}$, when the field is raised to 0.175~T, consistent with the better power coupling predicted by the simulations combined with reduced radial losses. These experiments are an initial demonstration at low power. The next campaign will compare the shielded and unshielded antenna, measure the antenna resistance with and without plasma, extend the RF power and magnetic field, and resolve the plasma profiles radially and axially.

\appendix
\section{Numerical check of the magnetized simulations}
\label{app:accuracy}
\setcounter{figure}{0}\renewcommand{\thefigure}{A\arabic{figure}}
\begin{figure}[!htbp]
\centering
\includegraphics[width=0.45\textwidth]{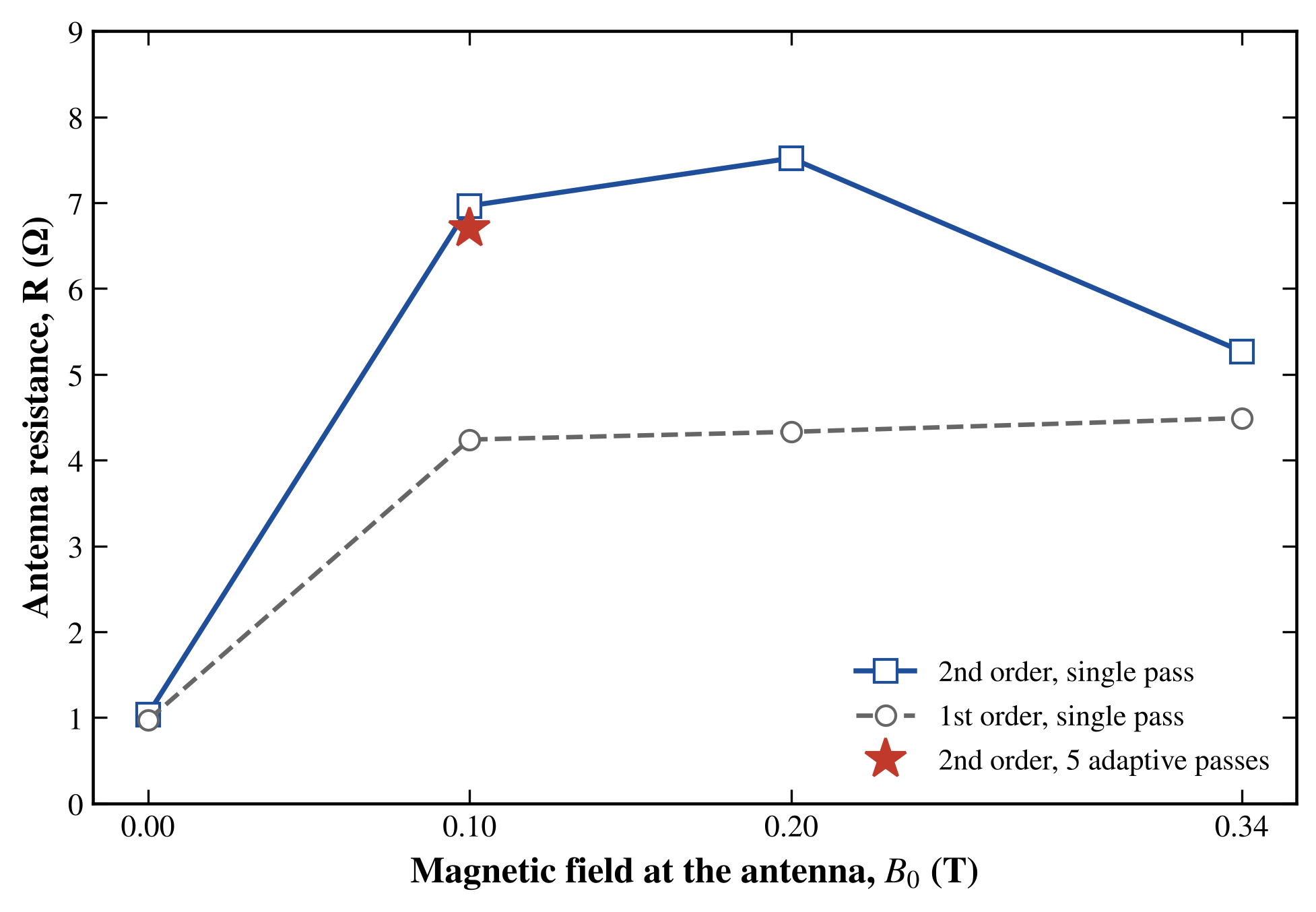}
\caption{Antenna resistance with plasma versus magnetic field: second-order elements, single pass (values used in the paper); first-order elements, single pass; and second-order elements with five adaptive passes at 0.1 T.}
\label{fig:A1}
\end{figure}

Without field, first-order and second-order elements agree within 7 \%. With field, first-order elements underestimate the resistance by about 35 \% at all field values, while a single second-order pass agrees within 4 \% with the adapted result. The single-pass second-order values were therefore used.

\end{document}